\pdfoutput=1
\documentclass{article}
\usepackage{iclr2027_conference,times}

\usepackage{graphicx}
\usepackage{flafter}
\usepackage{placeins}
\usepackage{booktabs}
\usepackage{amsmath,amssymb}
\usepackage{enumitem}
\usepackage{array}
\usepackage{hyperref}
\usepackage[T1]{fontenc}
\usepackage[utf8]{inputenc}

\graphicspath{{figures/}}

\title{Testing the Platonic Representation\\Hypothesis with Life-Event Models}

\author{Louis Boucherie$^{1,2,3}$ \& Sune Lehmann$^{2,3}$ \\
$^{1}$Columbia University\\
$^{2}$Technical University of Denmark\\
$^{3}$University of Copenhagen\\
\texttt{louis@louisboucherie.com}}

\iclrfinalcopy
\begin{document}
\maketitle

\begin{abstract}
Do models trained on life histories and language learn similar relationships between events?
We test the Platonic Representation Hypothesis by comparing (a) models trained on life-event histories, from nationwide Danish registries and from US hospital records, with (b) independently trained language models given descriptions of the same events.
Across life models of increasing size, we measure local alignment, whether the two representation spaces agree on which events are neighbours, and global alignment, whether they agree on the similarities between all pairs of events.
Following the Aristotelian critique, we calibrate these comparisons for chance agreement and layer selection.
Local alignment increases at every life-model size step for every language model in the original comparison.
Local alignment also increases with language-model scale and performance, which are nearly collinear, in this cohort and in a broader comparison of language models.
These local-alignment findings persist after controls for shared wording and coding categories.
Global alignment also exceeds chance for every pairing, but it stops increasing with life-model size beyond a few million parameters.
The results support partial, local agreement between life-event and language representations, consistent with the local form of the Platonic Representation Hypothesis, in a modality that shares no training data with language.
\end{abstract}

\section{Introduction}
\label{sec:intro}
As neural networks become more capable, do they learn increasingly similar relationships among the things they represent?
The Platonic Representation Hypothesis (PRH) proposes that models converge towards a shared statistical model of reality~\citep{huh2024prh}.
Its vision--language experiments show that better language models tend to agree more closely with vision models about which examples are neighbours.
That observation leaves open how much of the representation is shared: agreement about neighbours does not require agreement about distances or the geometry of the whole space.

The Aristotelian Representation Hypothesis makes this distinction central~\citep{groger2026aristotelian}.
Its authors show that model width and layer selection can inflate similarity scores, and use permutation calibration to account for these effects.
Local alignment survives this calibration.
However, the apparent scaling of global alignment largely disappears, and agreement about fine-scale distances is not retained.
Their results support the local component of the PRH.
We ask whether this pattern also holds for life-event models, and whether their agreement with language extends from local to global alignment.

We bring a new modality to this comparison: life histories assembled from linked Danish administrative registries.
The registries are extraordinarily comprehensive.
They cover the entire Danish population, about 10 million people, from the 1970s through 2023, and link hospital care, doctor visits and prescriptions with education and grades, employment and income, criminal justice and social care, and demographic events such as marriage, migration and changes of address~\citep{dstregisterdata,odgaard2026predictability}.
For people born during this period, the records follow them from birth.
Because the registries can be linked across years, one history can contain an occupation, a medical diagnosis and a family event, so a model trained on these histories can learn relationships that cross domains.
Access to these data is restricted, and they can be analysed only through Statistics Denmark.
As a secondary dataset, we use MIMIC-IV, the records of hospital stays in Boston, US \citep{johnson2023mimiciv} (Section~\ref{sec:p1}).

Our life models are trained to predict the next token in these chronological histories, following the sequence-modelling approach of \citet{savcisens2024life2vec} and \citet{odgaard2026predictability}, and they are not trained on the codes' descriptions.
Language models read descriptions of the same events but have never seen a registry history, because the histories are confidential.
The two sides therefore share no training data, and their only link is the human-written description of each code.
Consider the occupation ``weaving- and knitting-machine operators'' and the industry ``production of pullovers, cardigans etc.''
The two descriptions share no word.
A life model can place these codes close together because the same people hold that occupation and work in that industry; a language model can do so because text links knitting machines to knitwear.
When both models treat the two codes as neighbours, they agree about a relationship that neither learned from the other.
Agreement can also arise for less interesting reasons, such as similar wording or membership of the same coding category, and we control for both.

We compare local and global alignment under the same calibration, first for the language models of the original PRH experiment (the PRH cohort) and then for a broader set ranked by HellaSwag accuracy (the HellaSwag cohort).
Our contributions are:
\begin{itemize}[leftmargin=*,itemsep=1pt,topsep=2pt]
  \item A test of the PRH in a new modality, across two datasets, in which life-event and language models are trained separately and linked only at evaluation, through the descriptions of shared event codes.
  \item Evidence that local alignment, corrected for chance and layer selection, grows with life-model size across the whole range we train and with language-model scale and performance, which are nearly collinear, in both cohorts. It rises as the life model's validation loss falls, close to linearly from 100k upwards.
  \item Evidence that global alignment is above chance but scales differently: it stops growing once life models reach a few million parameters, and its relation to language performance depends on the language-model cohort.
  \item Evidence that US and Danish life models agree with each other on shared diagnoses, and generally more as either model grows (Section~\ref{sec:usdanish}).
\end{itemize}

\begin{figure}[!htbp]
  \centering
  \includegraphics[width=\linewidth]{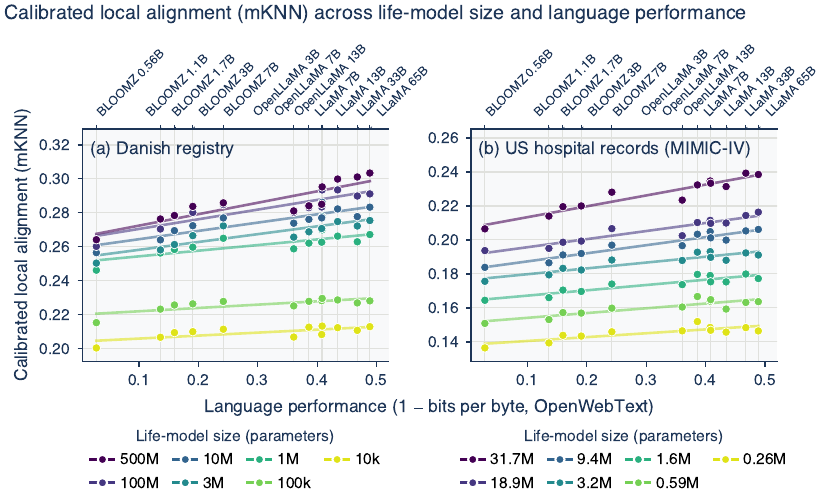}
  \caption{Local alignment across life-model sizes and language performance.
  Calibrated local alignment (mKNN) of the PRH cohort on 1{,}024 matched code--description pairs, using the best layer pair (Section~\ref{sec:setup}); calibration repeats this layer search in each of 200 permutations.
  (a) Danish registry life models; (b) life models trained on US hospital records (MIMIC-IV). Each panel has its own y axis.
  Colours identify life-model sizes; App.~Fig.~\ref{fig:prhspread} shows the range across training runs of the registry models.}
  \label{fig:prhlocal}
\end{figure}

\section{Related work}
\label{sec:related}
\paragraph{Representational convergence.}
\citet{huh2024prh} report increasing vision--language alignment with capability and propose a co-occurrence kernel as its mechanism.
Subsequent studies examine convergence in chemistry, proteins and interatomic potentials~\citep{edamadaka2025matter,li2026mlip}, world models~\citep{li2026worldmodels}, astronomy~\citep{duraphe2025platonicuniverse}, and across layers and training~\citep{kapoor2025convergent}.
Network stitching provides a functional test of whether representations are interchangeable~\citep{bansal2021stitching}; our comparisons measure geometry instead.
Token-level comparisons with non-linguistic spaces follow work on colour and vision~\citep{abdou2021color,merullo2023linearly,sharma2024visioncheckup}.

\paragraph{Measurement.}
\citet{groger2026aristotelian} identify dimension-dependent chance baselines for global alignment measures and inflation from layer selection, and show that calibration can remove apparent global convergence.
We apply their calibration across sample sizes and separately examine how global alignment measures (CKA) depend on width~\citep{kornblith2019cka,davari2023cka}.
\citet{koepke2026platoscave} question both gallery-size robustness and continued capability scaling.
We treat the representation and its comparison metric as separate evaluation choices~\citep{sucholutsky2023aligned}.

\paragraph{Codes and language.}
Representations of medical codes have long been learned from patient records.
Med2Vec learns them from codes that occur within and across visits~\citep{choi2016med2vec}, BEHRT trains a transformer on longitudinal diagnosis histories~\citep{li2020behrt}, and cui2vec combines concept embeddings from insurance claims, clinical notes and biomedical articles and evaluates them against known clinical relations~\citep{beam2020cui2vec}.
These studies assess code representations against curated relations; they do not ask whether separately trained record and language models converge as they scale.
The closest comparison is \citet{noori2025snomed}, who find weak agreement between clinical co-occurrence and text similarity in MIMIC-IV notes.
We add a trained sequence model, scaling axes and measured baselines.
Other EHR encoders represent codes through their text descriptions~\citep{su2025medtok,hegselmann2025ehr}; \citet{liu2026lifesentence} instruction-tune an LLM on life courses written as text; and \citet{tchuitcheu2026table} apply PRH terminology to tables.
Our comparison instead uses separately trained models linked at evaluation by event descriptions.

\section{Setup}
\label{sec:setup}
\paragraph{Life models and event representations.}
We train autoregressive transformers to predict the next token in chronological registry histories (App.~\ref{app:data}).
A history is a sequence of records, such as a hospital contact or a year's income, and each record becomes one or more tokens.
To represent an event code, we average a block's hidden states over the occurrences of that code in a sample of 20{,}000 lives; these contextual vectors carry information from the preceding events.
Static input embeddings, which represent each code independently of its surroundings, serve as a supplementary representation.
The seven life models share a corpus and vocabulary and range from 10k to 500M non-embedding parameters; width grows from 16 to 1{,}600 while depth varies between 2 and 16 blocks (App.~\ref{app:lifemodels}).
Validation loss falls with size, and the gains diminish at the largest sizes (App.~\ref{app:lossscaling}).

\paragraph{Matched registry sample.}
The primary comparisons use the same 1{,}024 codes.
Each code belongs to one of 43 coding systems, such as ICD-10 diagnoses, prescribed drugs, occupations or industries.
Codes are paired with their English descriptions.
This sample size matches the original PRH and Aristotelian image--language experiments~\citep{huh2024prh, groger2026aristotelian}, and neighbours are found within the sample.
App.~Table~\ref{tab:rev-composition} gives their composition by domain.

\paragraph{Language models and performance.}
We compare the life models with two cohorts of large language models (LLMs).
The \emph{PRH cohort} consists of the 12 LLMs of the original PRH experiment: five BLOOMZ checkpoints (0.56B--7.1B), three OpenLLaMA checkpoints (3B, 7B and 13B) and four LLaMA checkpoints (7B--65B).
Their language performance is the authors' published score, $1-\text{bits per byte}$ on about 4M OpenWebText tokens, so higher means better text prediction.
The \emph{HellaSwag cohort} consists of 25 dense LLMs from six families with comparable ten-shot HellaSwag normalised-accuracy scores~\citep{zellers2019hellaswag}.
Both cohorts follow the PRH protocol on the same 1{,}024 codes.
We mean-pool each description's hidden states at every LLM layer and preprocess them as in the PRH code.
The candidate representations on each side are the individual layers (for life models, blocks) and their concatenation.
We compare every LLM candidate with every life-model candidate and report the best-scoring pair, the \emph{best layer pair}.
Our claims therefore concern the best-agreeing pair of representations within each pair of models, as in \citet{huh2024prh} and \citet{groger2026aristotelian}; App.~\ref{app:rev-scope} reports layers fixed in advance and static embeddings.
Some supplementary controls instead use text embedders, models trained to embed text rather than predict it.

\paragraph{Local and global alignment.}
Local alignment (mKNN) is the average fraction of nearest neighbours shared by the two representations,
\begin{equation}
\mathrm{mKNN}(X,Y)=\frac{1}{Nk}\sum_{i=1}^{N}|\mathcal{N}_X(i)\cap\mathcal{N}_Y(i)|.
\end{equation}
We use $k=10$ cosine neighbours and exclude the query itself, so a score of $0.20$ means that two of a code's ten neighbours are shared on average.
Global alignment asks whether the two spaces agree on the similarities between all pairs of events.
We measure it with centred kernel alignment (CKA) using a Gaussian (RBF) kernel~\citep{kornblith2019cka} with bandwidth $\sigma=1$ on row-normalised features, the default in the Aristotelian experiment code; App.~\ref{app:controls} gives the formula and the checks with other kernels.

\paragraph{Permutation calibration.}
We adopt the calibration of \citet{groger2026aristotelian}.
For each pair of models, 200 permutations shuffle which description belongs to which code while keeping each representation's geometry, and every permutation repeats the entire layer search.
The calibrated score is the amount by which the observed score exceeds the 95th percentile of these shuffled scores, rescaled so that perfect agreement stays at one; scores at or below that threshold become zero.

\section{Results}
\label{sec:results}

\subsection{Calibrated local alignment increases with language-model scale and performance}
\label{sec:p1}
Figure~\ref{fig:prhlocal} reproduces the local scaling pattern of the original Platonic Representation Hypothesis experiment: local alignment increases with life-model size and language performance.
For every one of the 12 LLMs of the PRH cohort, calibrated local alignment (mKNN) increases at each of the six steps from the 10k to the 500M life model.
Averaged over the LLMs, it rises from $0.209$ to $0.287$.
Across these LLMs, better language performance is associated with greater alignment at every life-model size, with Pearson correlations of $0.72$--$0.89$.
Every size step from 10k to 500M has a 95\% confidence interval over LLMs above zero, and so do these correlations at every size (App.~\ref{app:rev-ci}).
Calibration lowers the scores only slightly and leaves this pattern intact.

Panel~b shows the same test on MIMIC-IV, de-identified records of US hospital patients \citep{johnson2023mimiciv}.
We train next-code models with the Medical Event Data Standard \citep[MEDS;][]{arnrich2024meds,mcdermott2026meds} at seven sizes, from 0.26M to 31.7M parameters, and score them against the English descriptions of their codes with the same protocol and all 37 LLMs (App.~\ref{app:rev-mimic}).
Local alignment rises at every size step for every LLM in both cohorts, and it correlates with language performance at every size ($r\geq0.78$; App.~Table~\ref{tab:rev-mimic}).

\begin{figure}[!htbp]
  \centering
  \includegraphics[width=\linewidth]{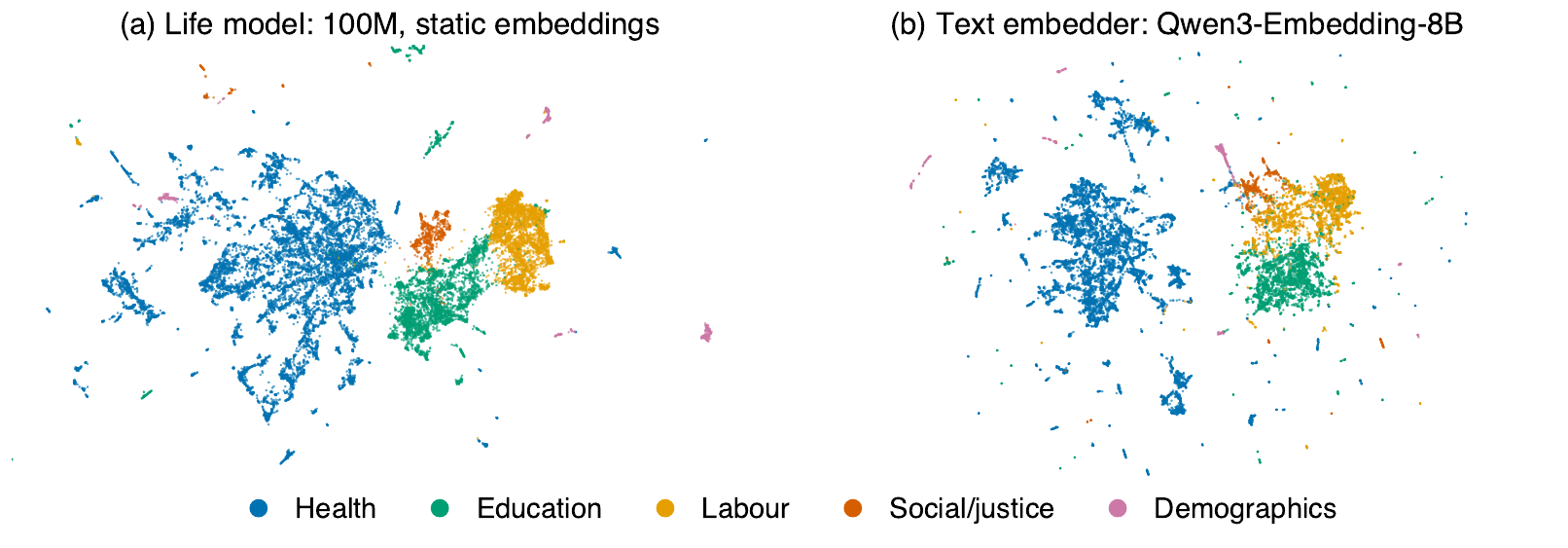}
  \caption{Event-code representations in a life model and a text embedder.
  Both panels show the same 23{,}657 event codes coloured by domain.
  (a) Static embeddings from the three-epoch checkpoint of the 100M life model.
  (b) Qwen3-Embedding-8B embeddings of the corresponding descriptions.
  Two-dimensional layouts (UMAP) are fitted directly on the full-width embeddings, independently in each space (cosine metric, 15 neighbours).}
  \label{fig:projection}
\end{figure}

Figure~\ref{fig:projection} shows that both spaces group event codes by domain, the coarsest structure they share; Section~\ref{sec:robust} tests how much of the alignment goes beyond such categories.

\subsection{The HellaSwag cohort strengthens the association}
\label{sec:p2}
Following the broader capability comparison in \citet{huh2024prh}, we repeat the protocol with the HellaSwag cohort, keeping the codes, preprocessing, layer search and calibration unchanged (App.~Fig.~\ref{fig:hellalife}).
Calibrated local alignment correlates strongly with HellaSwag accuracy at every life-model size ($r=0.88$--$0.93$).
Accuracy and LLM size are nearly collinear in this cohort ($r=0.96$ with log-parameters). At fixed size, the remaining association rests on two recent families, and in Pythia training checkpoints accuracy keeps rising late in training while alignment does not (App.~\ref{app:rev-capability}). We therefore interpret this result as an association with language-model scale.
These associations are stronger than in the PRH cohort and change little when any single LLM is omitted.
Every LLM aligns more with the largest life model than with the smallest, although for some, alignment dips slightly at intermediate steps.

\subsection{Local alignment follows life-model validation loss}
\label{sec:capacity}
\begin{figure}[!htbp]
  \centering
  \includegraphics[width=\linewidth]{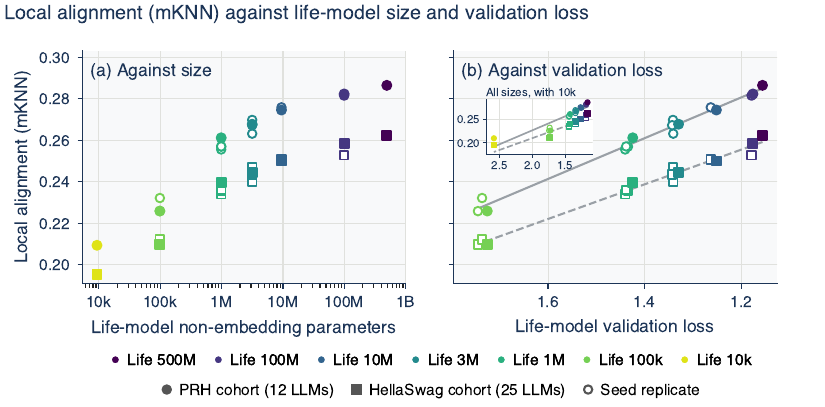}
  \caption{Local alignment against life-model size and validation loss.
  Each point averages one life-model run's calibrated local alignment (mKNN) over an LLM cohort.
  Circles represent the PRH cohort and squares the HellaSwag cohort.
  Colours indicate life-model size, and open markers indicate seed replicates.
  (a) Against non-embedding parameters; (b) against best validation loss, with better models to the right.
  Panel (b) omits the 10k runs (validation loss $2.59$); its lines are least-squares fits from 100k to 500M. The inset shows all sizes, with the 10k runs and the fits that include them.}
  \label{fig:capacity}
\end{figure}

Local alignment tracks the life model's validation loss more closely than its parameter count.
Figure~\ref{fig:capacity} compares each run's mean local alignment with its parameter count and validation loss, including seed replicates.
From 100k upwards, local alignment follows an almost linear relationship with validation loss in both cohorts ($r=-0.99$).
A decrease of $0.1$ in loss corresponds to about $0.01$ more calibrated local alignment.
The 10k model aligns more than this relationship predicts, so the fit applies only from 100k upwards; across all sizes, including 10k, alignment rises as loss falls (Spearman $-0.97$; App.~\ref{app:rev-10k}).

At a fixed parameter budget (App.~\ref{app:shape}), a deeper model matches the reference in both loss and alignment, while a single-block model predicts less well and aligns less.
The small gain in local alignment from 100M to 500M is consistent with the small improvement in validation loss.
Both gains diminish on this fixed corpus, suggesting data limitation under the tested training recipe.

\subsection{Global alignment is above chance but stops growing early}
\label{sec:p3}
\begin{figure}[!htbp]
  \centering
  \includegraphics[width=\linewidth]{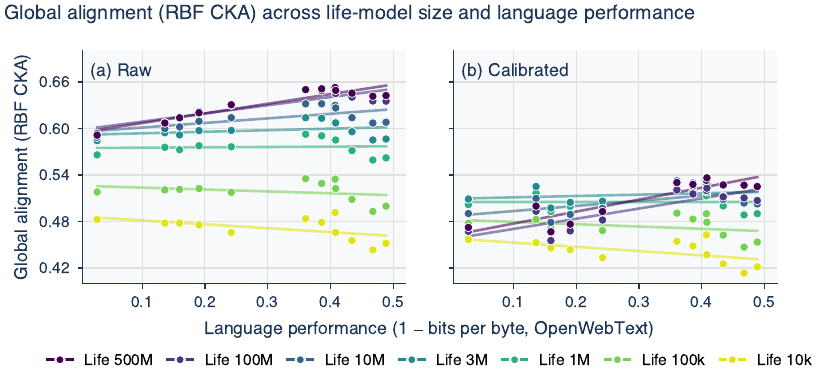}
  \caption{Global alignment (RBF CKA) shows shared structure, but less consistent scaling with language performance than local alignment.
  (a) Raw and (b) calibrated scores use the PRH cohort and the same 1{,}024 codes and layer candidates as Figure~\ref{fig:prhlocal}, for all seven life-model sizes.
  The Gaussian kernel bandwidth is fixed at $\sigma=1$ on row-normalised features.
  Each of 200 permutations repeats layer selection.
  Panels share axis limits, and lines are pooled linear fits.
  After calibration the larger life models lie closer together, and all remain above chance.}
  \label{fig:prhcka}
\end{figure}

Global alignment (RBF CKA; same models, codes and layer search) is above chance for all 84 model pairs, but it stops growing early.
Before calibration, larger life models score higher, particularly compared with the smallest (Fig.~\ref{fig:prhcka}a).
After calibration, the ranges for the 1M to 500M models overlap substantially (Fig.~\ref{fig:prhcka}b).

\begin{figure}[!htbp]
  \centering
  \includegraphics[width=\linewidth]{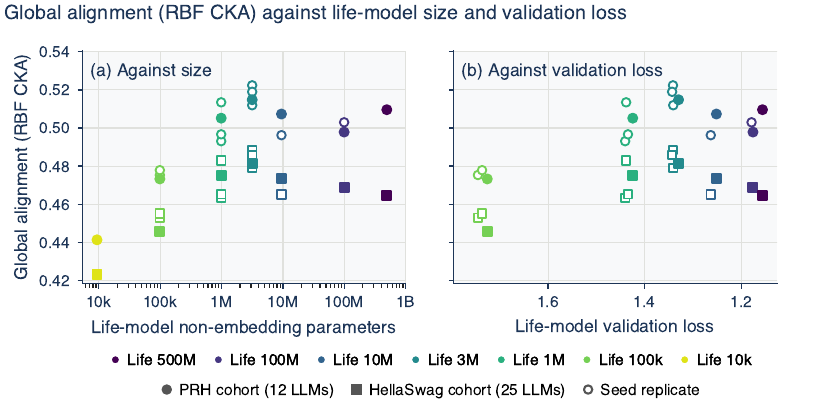}
  \caption{Global alignment against life-model size and validation loss, as in Figure~\ref{fig:capacity}.
  Each point averages one life-model run's calibrated global alignment (RBF CKA) over the LLMs of a cohort: circles for the PRH cohort, squares for the HellaSwag cohort.
  Open markers indicate seed replicates.
  (a) Against non-embedding parameters; (b) against best validation loss, with better models to the right, omitting the 10k runs.}
  \label{fig:capacitycka}
\end{figure}

Averaged over the LLMs, calibrated global alignment rises up to 1M--3M parameters and then levels off near $0.5$, even though validation loss keeps falling (Fig.~\ref{fig:capacitycka}); local alignment, by contrast, keeps following the loss (Section~\ref{sec:capacity}).

The relationship with language performance depends on the cohort.
In the PRH cohort, better LLMs align less with the two smallest life models and more with the two largest (App.~Table~\ref{tab:prhtrends}).
In the HellaSwag cohort, better LLMs align more at every life-model size ($r\geq0.84$), including within the Pythia family (App.~Fig.~\ref{fig:hellacka}).
Larger LLMs in this cohort also align more: the correlation with log-parameters is almost as strong ($r=0.81$--$0.84$).
\citet{groger2026aristotelian} also find above-null global alignment for every image--language pair, but only a weak capability trend after calibration.
In the PRH cohort, the change of sign is a contrast between LLM families: with family means removed, the correlation is negative or close to zero at every life-model size (App.~\ref{app:rev-global}).
The plateau is consistent with coding-system structure that even small life models capture: the part of global alignment between coding systems is high and flat, while the part within coding systems keeps rising with size.
Its link with language performance is therefore cohort-dependent and not robust, as \citet{groger2026aristotelian} find for images.
Life models of different shape can differ in how their global alignment relates to language performance even at nearly equal validation loss (App.~\ref{app:shape}).
On MIMIC-IV, global alignment does not rise with life-model size (App.~\ref{app:rev-mimic}).

\subsection{US and Danish life models converge on shared diagnoses}
\label{sec:usdanish}
\begin{figure}[!htbp]
  \centering
  \includegraphics[width=0.65\linewidth]{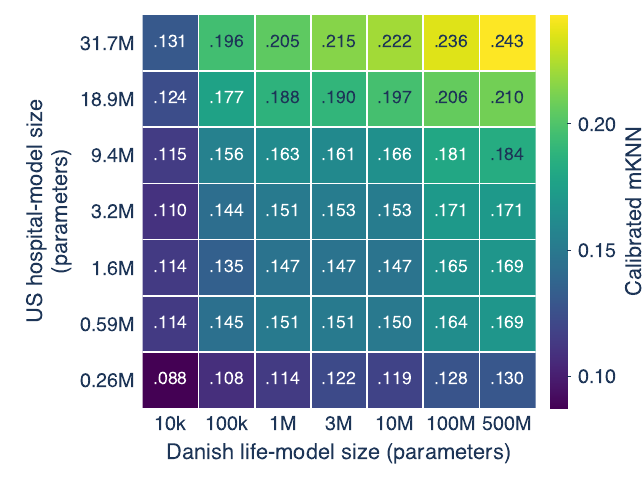}
  \caption{Agreement between US hospital models (MIMIC-IV) and Danish life models (registry) on 182 shared ICD-10 categories.
  Calibrated local alignment (mKNN, $k=10$, 200 permutations) for all 49 combinations of a US model (seven sizes, 0.26M to 31.7M parameters) and a Danish model (10k to 500M).
  Rows are US models and columns are Danish models; agreement rises towards the top right, where both models are largest.}
  \label{fig:usdanish}
\end{figure}

The US and Danish life models share neither data nor text, so their agreement with each other tests convergence within the life-event modality, across two different health systems.
Both countries use ICD-10 codes for diagnoses.
We compare every US model with every Danish model on the 182 ICD-10 categories that both vocabularies contain, with the same calibrated mKNN (App.~\ref{app:usdanish}).
Agreement generally rises with the size of either model, from $0.088$ for the smallest pair of models to $0.243$ for the largest (Figure~\ref{fig:usdanish}).
It remains under a stricter null that permutes categories only within ICD-10 chapters, and when neighbours must come from another chapter.
The agreement therefore holds across these two health systems and does not reduce to ICD-10 chapter membership.

\section{What do the registry controls establish?}
\label{sec:robust}
Could coding categories, similar wording or simple co-occurrence explain the agreement?
Registry codes belong to categories, and their descriptions often contain category names.
The permutation calibration of Section~\ref{sec:setup} leaves this shared structure in place.
We test these explanations below, then examine how the results depend on the representation and code sample.

Table~\ref{tab:controlsummary} summarises the category, wording and dimension controls for the PRH cohort.
Each entry measures whether better language performance is still associated with greater local alignment after a control.
The association remains positive for life models of 1M parameters and above under every control in this table.
It is less stable for the smallest models, whose local alignment outside coding categories is close to the null.

\begin{table}[!t]
  \centering\small
  \caption{Does the association with language performance survive each control?
  Entries give Pearson $r$ between language performance and calibrated local alignment (mKNN) across the 12 LLMs of the PRH cohort (Figure~\ref{fig:prhlocal}).
  Columns identify life models; rows identify controls.
  Scores use the same 1{,}024 codes and 200 permutations, with layer selection repeated in every permutation.
  The first row repeats the comparison without registry controls.
  \emph{Null within coding system}: permutations shuffle codes only within their coding system, discounting agreement explained by membership.
  \emph{Neighbours outside the coding system}: neighbours are drawn only from other coding systems, in every space.
  \emph{Similarity after removing TF-IDF}: each LLM's similarities are regressed, query by query, on character and word TF-IDF similarity before neighbours are found (App.~\ref{app:nonobvious}).
  \emph{Candidates capped at 64 PCs}: representations wider than 64 dimensions are projected onto 64 principal components before the layer search.
  Full results: App.~Tables~\ref{tab:cohortcontrols} and~\ref{tab:cohortresample}.}
  \label{tab:controlsummary}
  \resizebox{\ifdim\width>\linewidth\linewidth\else\width\fi}{!}{\setlength{\tabcolsep}{4pt}
\begin{tabular}{lrrrrrrr}
\toprule
Control & 10k & 100k & 1M & 3M & 10M & 100M & 500M \\
\midrule
No restriction (Fig.~\ref{fig:prhlocal}) & 0.72 & 0.77 & 0.81 & 0.87 & 0.89 & 0.88 & 0.88 \\
Null within coding system & 0.38 & 0.30 & 0.65 & 0.79 & 0.83 & 0.83 & 0.84 \\
Neighbours outside the coding system & -0.88 & 0.89 & 0.72 & 0.88 & 0.84 & 0.90 & 0.89 \\
Similarity after removing TF-IDF & 0.97 & 0.96 & 0.96 & 0.98 & 0.98 & 0.98 & 0.98 \\
Candidates capped at 64 PCs & 0.78 & 0.90 & 0.80 & 0.86 & 0.89 & 0.92 & 0.92 \\
\bottomrule
\end{tabular}
}
\end{table}

\paragraph{Agreement beyond coding categories.}
Removing coding categories weakens the association with language performance only for the smallest life models.
We repeat the primary comparison with permutations restricted to codes of the same coding system, with neighbours drawn only from other systems, and, for diagnoses, with finer ICD categories (App.~Table~\ref{tab:cohortcontrols}).
For life models of 1M parameters and above, better LLMs still align more under every restriction in both cohorts, and in the HellaSwag cohort the association stays strong from 100k upwards.
The smallest life models align little outside their own categories, so there is little left for language performance to explain.
Their correlations become unstable: in the PRH cohort they are weak or negative under some restrictions, and in the HellaSwag cohort the 10k model's association nearly disappears when neighbours come from other coding systems.

\paragraph{Growth beyond shared wording.}
Life models never read descriptions, yet their neighbourhoods partly agree with a character-level TF-IDF representation of those descriptions, while untrained models show little such agreement (App.~\ref{app:variants}).
We use this TF-IDF representation as the wording baseline.

We separate each LLM's neighbours into those also found by TF-IDF and those it misses.
For each group, we measure the fraction that the life model also finds among its neighbours.
Recovery of both groups improves with life-model size, with a larger proportional increase for neighbours that wording does not predict.
In the PRH cohort, recovery from 10k to 100M grows by $31\%$ for TF-IDF neighbours, compared with $48\%$ for neighbours that TF-IDF misses and that also share no content word with the query, like the knitting-machine pair of the introduction.
Removing character and word TF-IDF similarity also leaves a strong association with language performance (Table~\ref{tab:controlsummary}).
On a larger set of 15{,}933 codes, text embedders also gain more over TF-IDF as the life model grows, levelling off at the largest sizes.

\paragraph{Agreement beyond co-occurrence counts.}
To test what simple registry statistics capture, we build count baselines from every life of the training cohort (App.~\ref{app:pmi}).
The strongest baseline records, for each code, how much more often each other token appears in the next record than chance predicts: a first-order Markov chain over records, stored as positive pointwise mutual information \citep[PPMI;][]{church1990pmi,bullinaria2007ppmi}.
These counts align with LLMs about as well as the 100k life model and better than the 10k model.
In the HellaSwag cohort, better LLMs also agree more with the counts, in both local and global alignment.
Every life model from 1M parameters upwards aligns better than the counts, for every LLM in both cohorts.
Between 1M and 100M, the margin over the counts nearly doubles, to $0.05$ in the PRH cohort, or about half an extra shared neighbour in ten.
The margin is larger for better LLMs from 3M upwards in the HellaSwag cohort, but clearly so only at 100M in the PRH cohort.

\paragraph{Dependence on the representation and gallery.}
The increase in alignment with size holds for contextual vectors.
Static input embeddings behave differently.
On matched codes, the 3M model's static embeddings align slightly more than its contextual vectors (App.~Table~\ref{tab:contextual}), but across all codes with descriptions their alignment peaks at 3M instead of rising with size (App.~\ref{app:lifescale}).
The sampled codes also matter: resampling keeps the language-performance associations positive, yet changes their strength substantially in the PRH cohort (App.~Table~\ref{tab:cohortresample}).
Capping representation width preserves the positive associations as well.

\paragraph{Further controls.}
Input frequency does not explain the trend: with permutations restricted to frequency deciles, or log-frequency regressed out of both representations, every LLM of the PRH cohort still gains local alignment at every size step from 10k to 500M, and 22 to 25 of the 25 HellaSwag-cohort LLMs do (App.~\ref{app:rev-frequency}).
On galleries of up to 15{,}933 codes, the size trend and its link with performance hold for the 25 HellaSwag-cohort LLMs (App.~\ref{app:rev-zoom}). Both also hold when code vectors are averaged over women, men or birth cohorts only (App.~\ref{app:rev-subsets}).
Life models trained on shuffled histories score at the level of first-order transition counts, so the local advantage over these counts depends on temporal order (App.~\ref{app:rev-shuffled}).

\section{Discussion}
\label{sec:discussion}
Our strongest finding concerns local alignment: larger life models agree more with language models about neighbouring event codes, and language models agree more with life models as they grow and perform better.
Both findings survive calibration that repeats layer selection.
The HellaSwag cohort extends this result to 25 LLMs (Section~\ref{sec:p2}): better performance is associated with greater local alignment at every life-model size tested, so the pattern holds beyond the PRH cohort and its benchmark.
Scale and performance are nearly collinear in both cohorts, and too few of our language models have the same size and different performance to separate the two.

The models also share global structure, but it scales less consistently.
Along the life-model axis, calibrated global alignment barely changes from 1M parameters upwards, while validation loss keeps falling.
Along the language axis, it grows with language performance in the HellaSwag cohort almost as strongly as local alignment does.
In the PRH cohort the association turns from negative for the smallest life model to strongly positive for the largest, and at a fixed budget it changes with life-model shape.
In the PRH cohort this association is a contrast between LLM families, so we do not interpret it as a capability trend.
Agreement about fine-scale distances is weak and depends on which codes are sampled (App.~\ref{app:controls}).
This matches the Aristotelian account, in which models agree more on neighbours than on detailed distances.

Unlike in vision--language studies, the two sides here share no training data, so their agreement cannot come from shared inputs.
From 1M parameters upwards, the life models agree with language models on neighbours beyond what wording, coding categories and co-occurrence counts reproduce, and this extra agreement grows with life-model size.
The same pattern appears on US hospital records, and US and Danish life models agree with each other on shared diagnoses (Sections~\ref{sec:p1} and~\ref{sec:usdanish}).
These results concern contextual representations at the best-agreeing layers; the registry models' static input embeddings do not show the size trend (App.~\ref{app:rev-scope}).
We interpret this as partial, local agreement between the two kinds of representation.

\section{Limitations}
\label{sec:limitations}
The main limitation is data.
The registry life models are trained on the histories of one country, about 10 million people, and the 500M model improves validation loss by only $0.020$ over the 100M model, consistent with data limitation under the tested training recipe (App.~\ref{app:lossscaling}).
With more data, larger life models could keep improving in prediction, and we expect alignment to grow with them.
Registries from other countries or larger populations could provide this data.
The registry data can be analysed only through Statistics Denmark.

Our controls address specific explanations.
The permutation calibration only tests whether codes and descriptions are matched better than chance; shared wording and coding categories are handled by the separate controls of Section~\ref{sec:robust}, and institutional structure that we did not measure may remain.
Registry codes and their descriptions both reflect shared human and institutional categories, although the agreement between US and Danish life models goes beyond the institutions of one country.
On the language side, performance rises with model size in both cohorts, so our correlations do not separate capability from size: in the HellaSwag cohort, calibrated local alignment correlates as strongly with log-parameters ($r=0.89$--$0.92$).

\subsection*{Reproducibility statement}
The alignment code, null-calibration procedures, result tables, the source data of the figures, and a pipeline that rebuilds the MIMIC-IV results from the credentialed dataset (\url{https://physionet.org/content/mimiciv/}) are available at \url{https://github.com/LCB0B/platonic-representation-hypothesis}.
Registry microdata cannot be shared, so life-model retraining requires access through Statistics Denmark.

\subsection*{Ethics statement}
Danish registry microdata were accessed through Statistics Denmark's research scheme, in compliance with GDPR and the Danish Data Protection Act.
Individuals are pseudonymised.
All model training and forward passes over person-level sequences took place inside the approved environment.
Model weights are not released.
MIMIC-IV is de-identified; the institutional review board of Beth Israel Deaconess Medical Center waived informed consent and approved the sharing of the resource \citep{johnson2023mimiciv}.
We accessed it through PhysioNet as credentialed users, after completing the required training in human-subjects research and signing its data use agreement.

\subsection*{AI use statement}
We used an LLM coding assistant for research ideation and execution, including summarising result tables, creating figures, summarising literature, and drafting the manuscript.
The authors reviewed the AI-assisted work and take responsibility for the final text and claims.

\appendix
\FloatBarrier
\section{PRH-style comparison: protocol, controls and robustness}
\label{app:prhcohort}
This appendix separates three checks: whether the primary result depends on the layer search, whether it survives registry-specific restrictions, and how much it varies across code samples and training runs.
The primary sample contains 1{,}024 codes drawn without replacement from the contextual subset with NumPy RandomState(0).
Token identifiers and descriptions are fixed before scoring and shared across all models and metrics.
This preserves the sample count and $k=10$ of the original cross-modal PRH comparison, with registry code--description pairs in place of WIT image--caption pairs; absolute scores remain specific to each dataset.

The PRH cohort consists of BLOOMZ-560M/1.1B/1.7B/3B/7.1B, OpenLLaMA-3B/7B/13B and original LLaMA-7B/13B/33B/65B.
The checkpoint named \texttt{huggyllama/llama-30b} is labelled 33B in the original figure.
All 12 checkpoints use unquantised half-precision inference with no description truncation; revisions and precision are recorded per model.
Mean pooling masks padding tokens, and the candidate set includes the embedding state, every transformer layer and their concatenation.
Life candidates are contextual block outputs and their concatenation, using the same final layer normalisation at each block.
The final-block caches agree with independently extracted contextual vectors up to half-precision rounding.

Clipping uses the exact global 95th-percentile absolute feature magnitude across sampled codes and layers, followed by row L2 normalisation of each candidate.
The PRH paper includes concatenated features among its comparisons; the released scoring loop only explicitly iterates over saved layers.
The same candidate set is used for mKNN and RBF CKA, but each metric selects its own maximum.

For each metric, the same 200 permutations are applied consistently across all layer pairs, and the maximum is recomputed within each permutation.
The calibrated score is $s_{\mathrm{cal}}=\max\{0,(s-\tau_{.95})/(1-\tau_{.95})\}$, where the threshold $\tau_{.95}$ is the $\lceil .95(K+1)\rceil$th order statistic of the observed and null scores, with $K=200$.
For all seven life-model sizes, all 84 observed pairings exceed every sampled permutation maximum for both metrics, giving add-one $p=1/201$ per pairing; these also pass Benjamini--Hochberg correction across the 84 pairs within each metric.
The calibrated score measures alignment above the permutation threshold on a scale where perfect agreement is one.
The unrestricted correspondence null does not condition on lexical similarity or coding categories.

Unless stated otherwise, every score in these appendices uses this scorer unchanged, with the primary 1{,}024 codes, 95th-percentile clipping and row normalisation, the best layer pair including concatenation, 200 permutations that repeat the whole layer search, mKNN with $k=10$ and RBF CKA with $\sigma=1$.
Confidence intervals (CIs) are 95\% percentile intervals over 10{,}000 bootstrap resamples of LLMs, so they resample the language models and not the codes. Each table states the life-model sizes it covers.
Performance is the published $1-\text{bits per byte}$ for the PRH cohort and HellaSwag accuracy for the HellaSwag cohort, unless stated otherwise.

\begin{table}[!htbp]
  \centering\small
  \caption{Language-performance correlations in the PRH cohort.
  Columns report Pearson $r$ with published OpenWebText performance.
  Best-layer scores include concatenation.
  100M and 500M are the best checkpoints of five- and three-epoch runs (App.~\ref{app:prhcohort}).}
  \label{tab:prhtrends}
  \resizebox{\ifdim\width>\linewidth\linewidth\else\width\fi}{!}{\begin{tabular}{lrrrr}
  \toprule
  & \multicolumn{2}{c}{Best-layer mKNN} & \multicolumn{2}{c}{Best-layer RBF CKA} \\
  Life model & Raw & Calibrated & Raw & Calibrated \\
  \midrule
  10k & .730 & .721 & -.525 & -.542 \\
  100k & .780 & .774 & -.288 & -.330 \\
  1M & .812 & .809 & .063 & .000 \\
  3M & .875 & .873 & .288 & .210 \\
  10M & .888 & .887 & .641 & .592 \\
  100M & .884 & .882 & .874 & .828 \\
  500M & .884 & .881 & .924 & .890 \\
  \bottomrule
\end{tabular}
}
\end{table}

The best-layer mKNN slope remains positive after omitting any one language checkpoint.
Fixing the middle language-model layer and final life-model layer gives raw performance correlations of $-0.08$, $0.11$, $0.43$, $0.43$, $0.52$ and $0.52$ across the six sizes through 100M.
Repeating the layer search in each permutation corrects its chance advantage; the selected and fixed-layer comparisons still evaluate different representations.
The RBF implementation was checked against independent float64 calculations of centring, concatenation, permutation indexing and self-alignment, including an actual 1{,}024-code comparison, which differed by less than $5\times10^{-8}$.

Mean calibrated global alignment (RBF CKA) stays between $0.49$ and $0.52$ from 1M to 500M (Fig.~\ref{fig:capacitycka}), peaking at 3M ($0.515$, compared with $0.510$ at 500M).
For comparison, \citet{groger2026aristotelian} report a pooled CKA capability correlation that falls from $0.83$ to $0.35$ after calibration.
Their pooled capability ranking differs from our performance measure and per-life-model correlations.
In App.~\ref{app:rev-dinov2}, we score DINOv2 with our pipeline. Pooled as in their analysis, the image trend weakens after calibration, as they report. Analysed per model, images and life events give the same result.

\subsection{Uncertainty over language models}\label{app:rev-ci}
Each size step compares an LLM with itself, so we test it as a paired difference.
Table~\ref{tab:rev-ci} gives, for each step, the mean change over LLMs, its LLM-bootstrap CI and the number of LLMs whose alignment rises, together with the correlation with performance and its CI at each size.
In the PRH cohort every LLM rises at every step from 10k to 500M, and every step's CI excludes zero.
In the HellaSwag cohort every step's CI excludes zero, and 22 to 25 of the 25 LLMs rise at each step.
The correlation with performance has a CI above zero at every size in both cohorts.

The PRH cohort has three families, so a family-cluster bootstrap has only ten distinct resamples.
We use an exact within-family permutation test instead, which permutes performance only within families ($5!\cdot3!\cdot4!=17{,}280$ permutations).
With family means removed, local alignment correlates with performance at $r=0.79$--$0.86$, two-sided $p=0.015$--$0.038$, at every size.
In the HellaSwag cohort the family-demeaned correlation is $0.91$--$0.95$, with lower CI bounds of at least $0.81$.

Scoring every independently trained run on one 100{,}000-life extraction sample, 418 of the 420 comparisons of an LLM across adjacent sizes increase (36/36, 144/144, 143/144, 71/72 and 24/24 for the five steps from 10k to 100M).

\begin{table}[!htbp]
  \centering\small
  \caption{Uncertainty over LLMs for calibrated local alignment (mKNN), Figure~\ref{fig:prhlocal} and App.~Fig.~\ref{fig:hellalife}.
  The top rows give the Pearson $r$ with performance at each life-model size, with 95\% LLM-bootstrap CIs.
  The bottom rows give the mean paired change over LLMs at each size step, with its CI and the number of LLMs that rise.}
  \label{tab:rev-ci}
  \setlength{\tabcolsep}{4pt}
  \resizebox{\linewidth}{!}{%
  \begin{tabular}{lccccccc}
    \toprule
    & 10k & 100k & 1M & 3M & 10M & 100M & 500M \\
    \midrule
    PRH, $r$ & 0.72 & 0.77 & 0.81 & 0.87 & 0.89 & 0.88 & 0.88 \\
    \quad CI & [0.20, 0.91] & [0.40, 0.92] & [0.43, 0.94] & [0.58, 0.97] & [0.66, 0.97] & [0.65, 0.96] & [0.67, 0.98] \\
    HellaSwag, $r$ & 0.88 & 0.92 & 0.92 & 0.92 & 0.93 & 0.92 & 0.93 \\
    \quad CI & [0.76, 0.94] & [0.83, 0.96] & [0.83, 0.96] & [0.85, 0.96] & [0.85, 0.96] & [0.85, 0.96] & [0.85, 0.96] \\
    \midrule
    Step & & 10k$\to$100k & 100k$\to$1M & 1M$\to$3M & 3M$\to$10M & 10M$\to$100M & 100M$\to$500M \\
    \midrule
    PRH, change & & $+0.017$ & $+0.035$ & $+0.007$ & $+0.007$ & $+0.008$ & $+0.004$ \\
    \quad CI & & [0.016, 0.018] & [0.034, 0.037] & [0.005, 0.008] & [0.006, 0.007] & [0.007, 0.009] & [0.002, 0.007] \\
    \quad LLMs up & & 12/12 & 12/12 & 12/12 & 12/12 & 12/12 & 12/12 \\
    HellaSwag, change & & $+0.014$ & $+0.030$ & $+0.005$ & $+0.005$ & $+0.008$ & $+0.004$ \\
    \quad CI & & [0.012, 0.017] & [0.028, 0.032] & [0.003, 0.006] & [0.005, 0.006] & [0.008, 0.009] & [0.003, 0.005] \\
    \quad LLMs up & & 25/25 & 25/25 & 22/25 & 25/25 & 25/25 & 24/25 \\
    \bottomrule
  \end{tabular}}
\end{table}

\subsection{Agreement within each modality}\label{app:withinmodality}
Table~\ref{tab:withinmodality} scores pairs of language models and pairs of life models on the same 1{,}024 codes, with the same clipping, layer search and permutation calibration as the cross-modal comparison.
The 12 LLMs share $0.688$ of their neighbours on average ($0.575$--$0.827$), more within a family ($0.780$) than across families ($0.651$).
Life models of 1M parameters and above agree at $0.563$--$0.750$, around the agreement of independently trained runs of the same size ($0.625$--$0.695$), and the 100M and 500M models agree most ($0.750$); pairs involving the 10k or 100k model agree less ($0.376$--$0.575$).
Cross-modal alignment thus reaches about $0.3$ of the within-modality level at 10k and $0.4$ at 100M and 500M ($0.282$ and $0.287$, against means of $0.64$--$0.69$).
Both references benefit from shared inputs, because the LLMs read the same description strings and the life models train on the same histories.
Life-model pairs take every size from one 100{,}000-life extraction sample.
Pairing the 20{,}000-life vectors of Figure~\ref{fig:prhlocal} with the 100M vectors instead lowers agreement by up to $0.09$, whereas swapping the extraction sample changes cross-modal scores by at most $0.004$.

\begin{table}[!htbp]
  \centering\small
  \caption{Local alignment within and across modalities on the primary 1{,}024 codes (calibrated best-layer mKNN, $k=10$, 200 permutations repeating the layer search).
  $n$ counts pairs; means and ranges are over pairs.
  Life-model pairs use one 100{,}000-life extraction sample (3M: the seed-73 run); independent runs are the same-size pairs of Figure~\ref{fig:prhspread} at 100k, 1M, 3M and 10M.
  Cross-modal rows repeat Figure~\ref{fig:prhlocal}a.}
  \label{tab:withinmodality}
  \resizebox{\ifdim\width>\linewidth\linewidth\else\width\fi}{!}{\begin{tabular}{lrcc}
\toprule
Pairs of representations & $n$ & Mean & Range \\
\midrule
\multicolumn{4}{l}{\emph{Between language models (12 LLMs)}} \\
all pairs & 66 & 0.688 & 0.575--0.827 \\
same family & 19 & 0.780 & 0.721--0.827 \\
different families & 47 & 0.651 & 0.575--0.735 \\
\midrule
\multicolumn{4}{l}{\emph{Between life models}} \\
different sizes, both 1M or larger & 10 & 0.639 & 0.563--0.750 \\
different sizes, one of them 10k or 100k & 11 & 0.478 & 0.376--0.575 \\
independent runs of the same size & 13 & 0.658 & 0.625--0.695 \\
\midrule
\multicolumn{4}{l}{\emph{Between life and language models (Figure 1)}} \\
10k life model & 12 & 0.209 & 0.200--0.213 \\
1M life model & 12 & 0.261 & 0.246--0.270 \\
100M life model & 12 & 0.282 & 0.260--0.293 \\
500M life model & 12 & 0.287 & 0.264--0.303 \\
\bottomrule
\end{tabular}
}
\end{table}

\subsection{Training replicates}
\begin{figure}[!htbp]
  \centering
  \includegraphics[width=.8\linewidth]{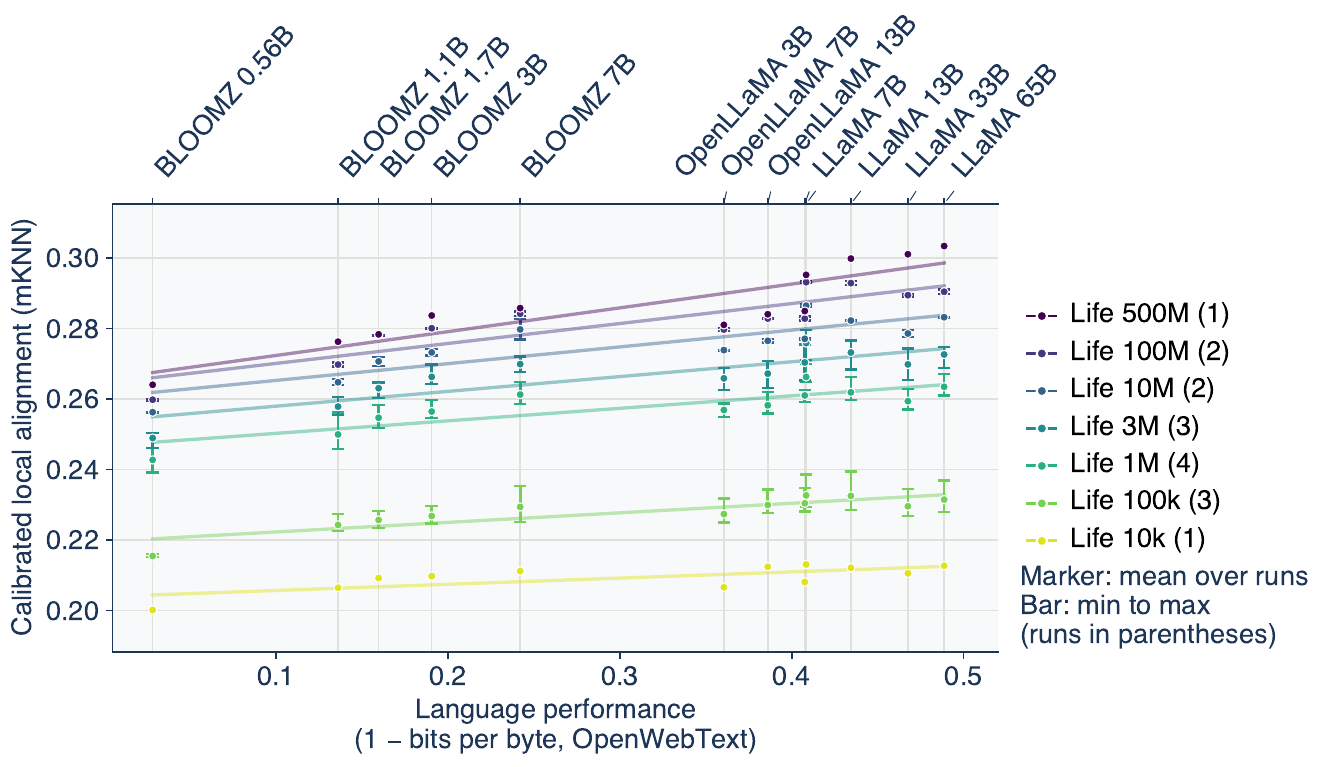}
  \caption{Run-to-run spread of calibrated local alignment in the PRH cohort.
  Same axes and LLMs as Figure~\ref{fig:prhlocal}a. Runs shown in Figure~\ref{fig:prhlocal} use its values.
  Markers are means over the independently trained runs of a size (number in the legend) and bars span their range: the primary five-epoch run and three-epoch seed replicates at 100k, 1M and 10M, the primary run and one seed replicate at 100M, three-epoch seed replicates at 3M, and single runs at 10k and 500M.
  The widest range is $0.011$ (100k, LLaMA 13B).}
  \label{fig:prhspread}
\end{figure}

Independently trained replicates were extracted in the same way at five sizes.
At 100k and 1M, we compare the primary five-epoch run with two and three seed replicates, respectively, each trained for three epochs.
At 3M, we compare three seed replicates, each trained for three epochs.
At 10M and 100M, we compare each primary run with one seed replicate; the replicate validation losses are $1.263$ and $1.179$, respectively.
Figure~\ref{fig:prhspread} shows their range; runs that appear in Figure~\ref{fig:prhlocal} use its values.
The widest per-LLM range is $0.011$ (100k, LLaMA 13B), and median ranges are $0.001$--$0.007$.
The pooled correlation of a single run differs from the main-text value by up to $0.14$ (100k).

The validation-loss fits in Figure~\ref{fig:capacity} use 16 runs from 100k to 500M in each LLM cohort.
No primary or replicate run lies more than $0.005$ in calibrated mKNN from its cohort's fitted line.
In the PRH cohort, the 10k model lies above the extrapolated line ($0.209$ observed versus $0.144$ predicted).
For global alignment (Fig.~\ref{fig:capacitycka}), the correlation with validation loss over the same range is $r=-0.72$.

\subsection{HellaSwag cohort}
\begin{figure}[!htbp]
  \centering
  \includegraphics[width=\linewidth]{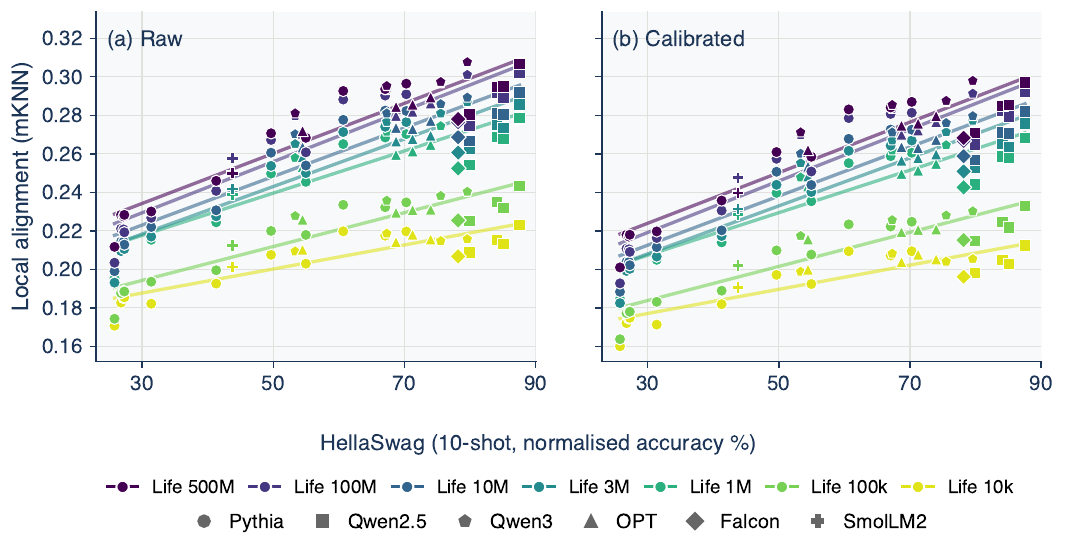}
  \caption{HellaSwag cohort: language performance versus local alignment under the protocol of Figure~\ref{fig:prhlocal}.
  (a) Raw and (b) permutation-calibrated best-layer local alignment (mKNN) for 25 dense LLMs with comparable ten-shot HellaSwag normalised-accuracy scores and all seven life-model sizes, on the same 1{,}024 codes as Figures~\ref{fig:prhlocal}--\ref{fig:prhcka}.
  Calibration repeats the layer search, including concatenations, in each of 200 permutations.
  Colours identify life-model size and marker shapes identify LLM family.
  Panels share axis limits, and lines are pooled linear fits.
  Benchmark sources are described under \emph{HellaSwag scores} in App.~\ref{app:prhcohort}.}
  \label{fig:hellalife}
\end{figure}

Figure~\ref{fig:hellalife} shows the comparison of Section~\ref{sec:p2}; it uses 25 LLMs at the checkpoint revisions of their HellaSwag evaluations.
The cohort spans 14M--72B parameters across Pythia, Qwen2.5, Qwen3, OPT, Falcon and SmolLM2.

\begin{figure}[!htbp]
  \centering
  \includegraphics[width=\linewidth]{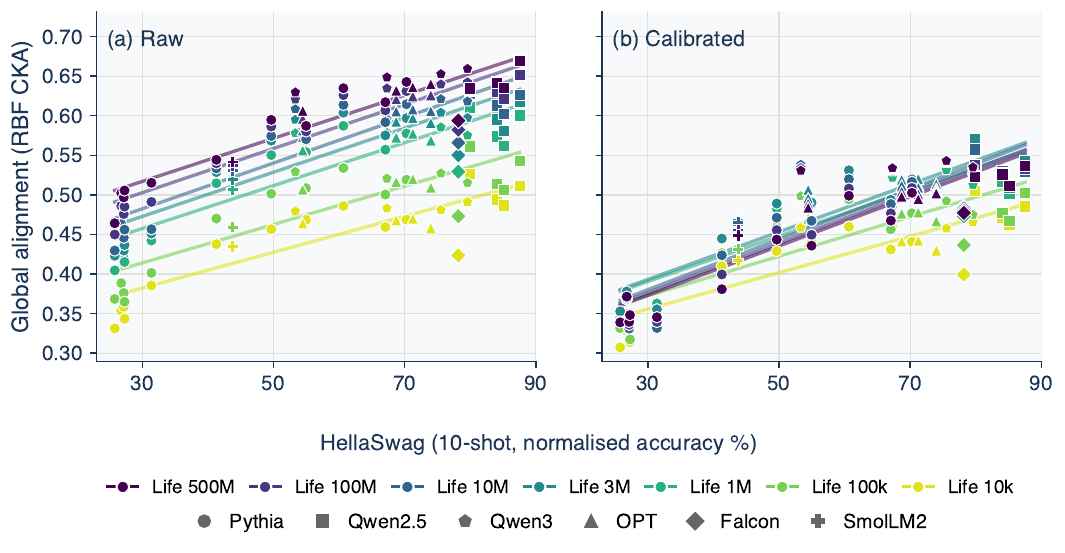}
  \caption{HellaSwag cohort: global alignment (RBF CKA) against language performance, the counterpart of Figure~\ref{fig:hellalife}.
  (a) Raw and (b) permutation-calibrated best-layer RBF CKA ($\sigma=1$ on row-normalised features) for the 25 LLMs and the 1{,}024 codes of Figure~\ref{fig:hellalife}; each of 200 permutations repeats the layer search, including concatenations.
  Colours identify life-model size and marker shapes identify LLM family; lines are pooled linear fits per life-model size.}
  \label{fig:hellacka}
\end{figure}

For 22 of the 25 LLMs, alignment increases at every life-model size step from 10k to 100M (for 21 through 500M).
All 25 align more with the 500M model than with the 10k model, and 24 align more with 500M than with 100M.
Every hidden state, including the embedding state, is mean-pooled over each description's tokens on the same 1{,}024 codes, in BF16 on one GPU with CPU and disk offloading for the largest models; no quantisation or truncation is applied.
The life-side candidates, clipping, best-pair search and 200-permutation calibration are identical to the original-cohort analysis.
Calibrated correlations with HellaSwag are $0.88$--$0.93$ across life-model sizes, and $0.89$--$0.92$ with log-parameters.
For global alignment (RBF CKA), they are $0.84$--$0.91$ with HellaSwag, $0.92$--$0.96$ within the 11 Pythia models and $0.81$--$0.84$ with log-parameters.
Within-family calibrated correlations are $0.96$--$0.98$ for Pythia (eleven models, including the standard-Pile 70M checkpoint, so this is not a same-training-data estimate), $0.91$--$0.99$ for Qwen2.5, $0.89$--$1.00$ for OPT and $0.65$--$1.00$ for the four Qwen3 models.
Leaving out any single LLM keeps every pooled correlation within $0.86$--$0.94$.
The change from the full-cohort correlation is at most $0.02$.
The smallest Pythia models select the input embedding state.
Among 119 pairings involving LLMs of at least 1B parameters, 113 select a single layer at 62--97\% of model depth and the rest select concatenation.
SmolLM2 selects a layer about a third of the way through the model.
The optimal representation therefore changes with the language model; it is not consistently the final layer.
All 175 calibrated scores exceed their permutation thresholds.

\subsection{HellaSwag scores}
Figure~\ref{fig:hellalife} combines archived ten-shot HellaSwag scores~\citep{zellers2019hellaswag,openllmresults} with new evaluations on the same 10{,}042 archived prompts.
Archived scores cover Pythia, Qwen2.5-7B/14B and OPT-1.3B/6.7B/13B.
We evaluate Qwen2.5-32B/72B, OPT-30B, Falcon-7B, SmolLM2-135M and the Qwen3 base models (0.6B, 1.7B, 4B and 8B) in BF16, without quantisation, truncation or a sample limit.
Tokenisation, answer labels and length normalisation were checked against archived predictions; a Pythia-1B rerun differs by one question.
The archived GPT-2 run truncates prompts and is excluded, as are the two Mixtral MoE models.

The HellaSwag cohort spans six families, and eleven of its 25 checkpoints are Pythia models.
Family-specific fits address this imbalance, but do not separate size from capability.
Checkpoint revisions, prompt hashes, source scores and evaluator details are retained in the supplementary evaluation records.

\subsection{Language-model size and performance}\label{app:rev-capability}
Across our cohorts, language performance and size are nearly collinear (HellaSwag accuracy and log-parameters correlate at $0.96$).
Table~\ref{tab:rev-capability} collects the size-adjusted analyses.
In the HellaSwag cohort, accuracy has a partial correlation of $0.42$--$0.47$ with local alignment at fixed log-parameters from 100k up, with a CI above zero at five of the six sizes.
This signal comes from two recent families. Without Qwen3 and SmolLM2 it is $-0.09$ to $0.03$, while removing any other single family leaves $0.31$--$0.64$.
Among LLMs of 1B parameters or more, and within families, the partial correlation has a similar size, but every CI includes zero.
In the PRH cohort it is not distinguishable from zero, and on MIMIC-IV it is close to zero.
Within $1.5\times$ size bins of 1B and above, the better-scoring LLM aligns more in only 42 of 108 comparisons.

To put both cohorts on one measure, we computed $1-\text{bits per byte}$ on one fixed public text sample for all 37 LLMs.
It ranks the 12 PRH LLMs as the published values do ($r=0.9995$) and correlates with HellaSwag accuracy at $0.87$.
On this measure local alignment correlates with performance at $0.81$--$0.86$ (lower CI bounds $0.65$--$0.74$) and at $0.79$--$0.85$ within families, but at fixed log-parameters the partial correlation falls to $0.25$--$0.39$, with a CI including zero except at 100M. Log-parameters at fixed performance have a partial correlation of $0.53$--$0.58$.

\begin{table}[!htbp]
  \centering\small
  \caption{Local alignment and performance at fixed LLM size.
  Partial correlations of calibrated mKNN with performance at fixed log-parameters (performance $\mid$ size) or with log-parameters at fixed performance (size $\mid$ performance), with 95\% LLM-bootstrap CIs. Ranges are over the life-model sizes listed.}
  \label{tab:rev-capability}
  \setlength{\tabcolsep}{4pt}
  \begin{tabular}{llllc}
    \toprule
    LLMs & Analysis & Life models & Range & CI includes 0 \\
    \midrule
    HellaSwag cohort (25) & performance $\mid$ size & 100k--500M & 0.42--0.47 & at 1 of 6 sizes \\
    & & 10k & 0.17 & yes \\
    & size $\mid$ performance & 100k--500M & 0.16--0.22 & at every size \\
    \quad within families & performance $\mid$ size & 100k--500M & 0.29--0.39 & at every size \\
    \quad $\geq$1B parameters (17) & performance $\mid$ size & 100k--500M & 0.31--0.41 & at every size \\
    \quad without Qwen3, SmolLM2 & performance $\mid$ size & 100k--500M & $-0.09$--$0.03$ & \\
    PRH cohort (12) & performance $\mid$ size & 10k--500M & 0.20--0.55 & at every size \\
    All 37, $1-$bpb & performance $\mid$ size & 10k--500M & 0.25--0.39 & except at 100M \\
    & size $\mid$ performance & 10k--500M & 0.53--0.58 & at no size \\
    MIMIC-IV, HellaSwag cohort & performance $\mid$ size & 7 sizes & $-0.08$--$0.32$ & \\
    & size $\mid$ performance & 7 sizes & 0.26--0.46 & \\
    \bottomrule
  \end{tabular}
\end{table}

Training checkpoints change performance at fixed size.
We extracted features of the 1{,}024 descriptions from Pythia-410M, 1.4B, 2.8B and 6.9B at nine training steps (1k to 143k) and scored each checkpoint against the life models (Table~\ref{tab:rev-pythia}).
HellaSwag accuracy at the final checkpoints matches the published values (e.g.\ 41.1 against 41.3 for Pythia-410M).
Early in training, alignment rises with accuracy at every size.
From step 16k onwards it does not. Accuracy keeps rising, but the within-size slope of alignment on accuracy is $0.0001$ $[-0.0005, 0.0004]$ per HellaSwag point, against $0.0014$ $[0.0009, 0.0020]$ across the four final checkpoints.
The two smaller models peak at steps 33k--66k and end lower.
Global alignment shows the same pattern (within-size slope $0.0004$ $[-0.0003, 0.0010]$ from step 16k).

\begin{table}[!htbp]
  \centering\small
  \caption{HellaSwag accuracy (\%) and calibrated local alignment (mKNN, mean over the six life models from 10k to 100M) of Pythia checkpoints at each training step.}
  \label{tab:rev-pythia}
  \setlength{\tabcolsep}{3.5pt}
  \begin{tabular}{l cc cc cc cc}
    \toprule
    & \multicolumn{2}{c}{410M} & \multicolumn{2}{c}{1.4B} & \multicolumn{2}{c}{2.8B} & \multicolumn{2}{c}{6.9B} \\
    \cmidrule(lr){2-3}\cmidrule(lr){4-5}\cmidrule(lr){6-7}\cmidrule(lr){8-9}
    Step & Acc. & mKNN & Acc. & mKNN & Acc. & mKNN & Acc. & mKNN \\
    \midrule
    1k & 25.9 & 0.176 & 26.0 & 0.178 & 26.0 & 0.177 & 25.8 & 0.176 \\
    2k & 27.1 & 0.190 & 27.9 & 0.190 & 28.0 & 0.191 & 28.2 & 0.176 \\
    4k & 29.3 & 0.203 & 31.9 & 0.215 & 33.0 & 0.208 & 32.4 & 0.206 \\
    8k & 32.1 & 0.215 & 36.9 & 0.231 & 38.9 & 0.234 & 39.4 & 0.232 \\
    16k & 35.2 & 0.224 & 41.6 & 0.235 & 44.8 & 0.243 & 47.0 & 0.243 \\
    33k & 37.4 & 0.228 & 46.6 & 0.242 & 50.5 & 0.249 & 55.0 & 0.250 \\
    66k & 39.7 & 0.229 & 51.3 & 0.242 & 56.0 & 0.249 & 61.6 & 0.250 \\
    100k & 41.4 & 0.223 & 53.8 & 0.235 & 59.1 & 0.248 & 64.9 & 0.252 \\
    143k & 41.1 & 0.209 & 54.7 & 0.228 & 60.7 & 0.250 & 66.5 & 0.250 \\
    \bottomrule
  \end{tabular}
\end{table}

\subsection{Registry-specific controls on the same codes}
Table~\ref{tab:cohortcontrols} repeats both cohort comparisons on the same 1{,}024 codes under the same best-layer protocol, with the layer search repeated inside every permutation, but with category-conditioned nulls and outside-category neighbours.
The permutation null shuffles the code correspondence within coding systems (43 on the full gallery) or within ICD chapters (on the 322 ICD-10 codes of the sample); the neighbour restrictions exclude candidates from the query's coding system, 3-character category or chapter in every space.
In the PRH cohort the pooled correlation with language performance remains positive for every life model of 1M parameters and above under every restriction ($0.49$--$0.90$); for the 10k and 100k models, whose outside-category alignment is within $0.02$ of the null, it is unstable.
In the HellaSwag cohort it remains $0.75$--$0.93$ for every life model from 100k upwards and $0.62$--$0.82$ for the 10k model, except outside the coding system ($0.16$); within families it is $0.77$--$1.00$ under the within-system null.
A description-only character TF-IDF baseline scored under the same protocol reaches raw mKNN of $0.047$--$0.106$ outside the chapter on the ICD gallery against $0.062$--$0.205$ for the LLMs; because the baseline is one number per life model and restriction, the increment over it has the same pooled correlation as the LLM score.

\begin{table}[!htbp]
  \centering\scriptsize
  \caption{Pooled Pearson correlations of calibrated best-layer mKNN with language performance in the primary cohorts, on the same 1{,}024 codes, under category-conditioned nulls and outside-category neighbour restrictions (200 permutations, layer search repeated in every permutation). The 100M and 500M columns use the checkpoints of App.~\ref{app:prhcohort}.}
  \label{tab:cohortcontrols}
  \resizebox{\ifdim\width>\linewidth\linewidth\else\width\fi}{!}{\begin{tabular}{llrrrrrrr}
\toprule
Neighbours & Null & 10k & 100k & 1M & 3M & 10M & 100M & 500M \\
\midrule
\multicolumn{9}{l}{\emph{PRH cohort (12 LLMs)}} \\
all 1,024 codes & unrestricted & 0.72 & 0.77 & 0.81 & 0.87 & 0.89 & 0.88 & 0.88 \\
all 1,024 codes & within coding system & 0.38 & 0.30 & 0.65 & 0.79 & 0.83 & 0.83 & 0.84 \\
outside the coding system & within coding system & -0.88 & 0.89 & 0.72 & 0.88 & 0.84 & 0.90 & 0.89 \\
ICD codes (322) & within chapter & -0.28 & 0.50 & 0.49 & 0.64 & 0.68 & 0.70 & 0.70 \\
ICD, outside 3-char category & within chapter & -0.35 & 0.60 & 0.55 & 0.69 & 0.70 & 0.74 & 0.74 \\
ICD, outside chapter & within chapter & 0.74 & 0.53 & 0.56 & 0.70 & 0.73 & 0.61 & 0.69 \\
\midrule
\multicolumn{9}{l}{\emph{HellaSwag cohort (25 LLMs)}} \\
all 1,024 codes & unrestricted & 0.88 & 0.92 & 0.92 & 0.92 & 0.93 & 0.92 & 0.93 \\
all 1,024 codes & within coding system & 0.82 & 0.91 & 0.91 & 0.92 & 0.93 & 0.93 & 0.93 \\
outside the coding system & within coding system & 0.16 & 0.75 & 0.87 & 0.89 & 0.91 & 0.93 & 0.93 \\
ICD codes (322) & within chapter & 0.72 & 0.86 & 0.90 & 0.89 & 0.91 & 0.90 & 0.91 \\
ICD, outside 3-char category & within chapter & 0.66 & 0.85 & 0.90 & 0.88 & 0.89 & 0.90 & 0.90 \\
ICD, outside chapter & within chapter & 0.62 & 0.84 & 0.86 & 0.88 & 0.89 & 0.90 & 0.90 \\
\bottomrule
\end{tabular}
}
\end{table}

\subsection{Input frequency}\label{app:rev-frequency}
A code's frequency could drive both sides, because frequent codes have better-estimated life-model averages and may also be frequent in text.
We measure frequency as the number of occurrences in the extraction sample and in the training cohort, and score the life models with code vectors averaged over one 100{,}000-life sample, as in App.~\ref{app:withinmodality}, under two controls.
The first restricts the permutations to shuffle codes only within frequency deciles.
The second regresses both log-frequencies out of every feature of both representations.

Under both, every PRH-cohort LLM rises at every step from 10k to 500M and the correlation with performance is as strong as without the control or stronger.
Neighbours defined by the two log-frequencies alone score at the null (calibrated mKNN $0.003$).
Pooling over 20{,}000 instead of 100{,}000 lives changes any LLM's score by at most $0.006$.
In the HellaSwag cohort the reference rises from $0.195$ to $0.259$, and under both controls 22 to 25 of the 25 LLMs rise at each step.

\subsection{Gallery sampling and dimension caps}
Table~\ref{tab:cohortresample} draws 20 random sub-galleries of 512 codes from the sample and recomputes clipping, neighbours and the layer selection inside each.
All raw language-performance correlations remain positive, but the PRH cohort is more sensitive to which codes are sampled than the HellaSwag cohort.
The table reports the means and ranges at each life-model size.
Calibration on the first five sub-galleries preserves this pattern: mean correlations range from $0.85$ to $0.93$ for the PRH cohort and from $0.89$ to $0.92$ for the HellaSwag cohort.

We also cap each candidate representation at 256 or 64 principal components before selecting layers, leaving narrower candidates unchanged.
Both caps preserve positive calibrated correlations in both cohorts (Table~\ref{tab:cohortresample}).
These sampling checks reuse the original codes; independent samples of new codes would require re-extracting every language model.

\begin{table}[!htbp]
  \centering\scriptsize
  \caption{Gallery-sampling and dimension-cap checks of the primary cohort correlations. Sub-galleries recompute clipping, neighbours and layer selection; PCA is fitted on the 1{,}024 codes for candidates wider than the cap; narrower candidates are unchanged. Dimension controls use 200 permutations; five sub-galleries use 100, and the remaining sub-galleries report raw scores.}
  \label{tab:cohortresample}
  \resizebox{\ifdim\width>\linewidth\linewidth\else\width\fi}{!}{\begin{tabular}{llrrrrrrr}
\toprule
Check & Statistic & 10k & 100k & 1M & 3M & 10M & 100M & 500M \\
\midrule
\multicolumn{9}{l}{\emph{PRH cohort (12 LLMs)}} \\
fixed sample & raw $r$ & 0.73 & 0.78 & 0.81 & 0.88 & 0.89 & 0.88 & 0.88 \\
20 sub-galleries of 512 & mean raw $r$ & 0.86 & 0.86 & 0.82 & 0.84 & 0.88 & 0.90 & 0.85 \\
 & min--max & 0.40--0.97 & 0.59--0.98 & 0.47--0.94 & 0.62--0.97 & 0.72--0.96 & 0.75--0.96 & 0.68--0.94 \\
PCA to 256 dimensions & calibrated $r$ & 0.68 & 0.84 & 0.76 & 0.88 & 0.92 & 0.90 & 0.93 \\
PCA to 64 dimensions & calibrated $r$ & 0.78 & 0.90 & 0.80 & 0.86 & 0.89 & 0.92 & 0.92 \\
\midrule
\multicolumn{9}{l}{\emph{HellaSwag cohort (25 LLMs)}} \\
fixed sample & raw $r$ & 0.88 & 0.92 & 0.92 & 0.92 & 0.92 & 0.92 & 0.93 \\
20 sub-galleries of 512 & mean raw $r$ & 0.89 & 0.91 & 0.90 & 0.91 & 0.92 & 0.91 & 0.91 \\
 & min--max & 0.83--0.91 & 0.86--0.93 & 0.87--0.93 & 0.88--0.93 & 0.90--0.95 & 0.89--0.94 & 0.90--0.94 \\
PCA to 256 dimensions & calibrated $r$ & 0.87 & 0.91 & 0.91 & 0.92 & 0.92 & 0.93 & 0.93 \\
PCA to 64 dimensions & calibrated $r$ & 0.87 & 0.91 & 0.91 & 0.92 & 0.92 & 0.92 & 0.92 \\
\bottomrule
\end{tabular}
}
\end{table}

\subsection{Sensitivity to the number of neighbours}\label{app:neighbours}
We repeat the PRH-cohort comparison with $k\in\{5,10,20\}$ on the same 1{,}024 codes and all seven life-model sizes.
Each $k$ uses the same primary checkpoints, clipping and candidate layers, including concatenations; the layer search is repeated in each of 200 shared correspondence permutations.
Table~\ref{tab:neighbours} tests the two scaling patterns in Figure~\ref{fig:prhlocal}: whether better language performance is associated with greater alignment, and whether alignment increases at every life-model size step.

The language-performance association remains positive at every $k$ and life-model size, with $r$ between $0.57$ and $0.93$; for every size it is highest at $k=20$, and calibration changes each correlation by at most $0.011$.
For all 12 LLMs, alignment increases at every life-model size step from 10k to 100M at $k=10$ and $k=20$; at $k=5$ it does so for eight, and the largest stepwise decrease in calibrated mKNN is $0.0016$.
Thus the language-performance scaling pattern persists across the three neighbourhood sizes, while strict stepwise life-model scaling through 100M holds at $k=10$ and $k=20$ but not at $k=5$.
All 252 calibrated scores across the three neighbourhood sizes exceed their permutation thresholds ($p=1/201$).
The $k=5$ and $k=20$ values are recomputed on CPU using prefixes of the same cosine ordering.

\begin{table}[!htbp]
  \centering\small
  \caption{Language-performance correlations at different neighbourhood sizes.
  For each life-model size, entries give Pearson $r$ between OpenWebText performance and raw or calibrated mKNN across the same 12 LLMs.
  All comparisons use the same 1{,}024 codes and one primary run per life-model size, with layer selection repeated in each calibration permutation at each $k$.
  The $k=10$ columns repeat the Figure~\ref{fig:prhlocal} correlations of Table~\ref{tab:prhtrends}.}
  \label{tab:neighbours}
  \begin{tabular}{lrrrrrr}
\toprule
& \multicolumn{2}{c}{$k=5$} & \multicolumn{2}{c}{$k=10$} & \multicolumn{2}{c}{$k=20$} \\
\cmidrule(lr){2-3}\cmidrule(lr){4-5}\cmidrule(lr){6-7}
Life model & Raw & Calibrated & Raw & Calibrated & Raw & Calibrated \\
\midrule
10k & 0.727 & 0.716 & 0.730 & 0.721 & 0.929 & 0.928 \\
100k & 0.576 & 0.571 & 0.780 & 0.774 & 0.929 & 0.926 \\
1M & 0.819 & 0.813 & 0.812 & 0.809 & 0.870 & 0.869 \\
3M & 0.698 & 0.691 & 0.875 & 0.873 & 0.917 & 0.914 \\
10M & 0.828 & 0.825 & 0.888 & 0.887 & 0.899 & 0.898 \\
100M & 0.846 & 0.841 & 0.884 & 0.882 & 0.929 & 0.926 \\
500M & 0.845 & 0.842 & 0.884 & 0.881 & 0.928 & 0.927 \\
\bottomrule
\end{tabular}

\end{table}

\subsection{Larger galleries and fewer neighbours}\label{app:rev-zoom}
With $k=10$ on 1{,}024 codes, a neighbourhood covers about 1\% of the gallery.
We score nested galleries of 1{,}024, 2{,}048, 4{,}096, 8{,}192 and all 15{,}933 contextual codes, each an extension of the previous one with NumPy RandomState(1), at $k=10$ and at $k/n\approx1\%$.
We extract every layer of the 25 HellaSwag-cohort LLMs on the descriptions of all 15{,}933 codes and keep the protocol of the main analysis, with the layer search repeated in each of 200 permutations.
The life models range from 10k to 500M.
The size trend and the correlation with accuracy hold at every gallery size (Table~\ref{tab:rev-zoom}).
On all 15{,}933 codes at $k=10$ ($k/n=0.06\%$), mean alignment rises at every step, for at least 22 of the 25 LLMs, and correlates with accuracy at $r=0.90$--$0.92$.
In all nine settings mean alignment rises at every step.
The CI of the gain includes zero for one step, from 3M to 10M on 4{,}096 codes at $k=10$, where 16 of the 25 LLMs rise.

In the PRH cohort we varied $k$ on the 1{,}024 codes (Table~\ref{tab:rev-ksweep}), with code vectors averaged over 100{,}000 lives, so its counts differ slightly from those of Table~\ref{tab:neighbours}, which uses 20{,}000.
For $k=3$ to $30$, mean alignment rises at every step and the correlation with performance at 1M has a CI above zero.
At $k=2$ the correlation with performance is positive except at 1M, where its CI includes zero.
So agreement at the scale of two neighbours is weaker, as \citet{koepke2026platoscave} find for images.

\begin{table}[!htbp]
  \centering\small
  \caption{Nested galleries, HellaSwag cohort (25 LLMs), full layer search.
  Columns give the mean calibrated mKNN at 10k and 500M, the size steps with a CI above zero, the fewest LLMs rising at any size step and the range of $r$ with HellaSwag accuracy over sizes.}
  \label{tab:rev-zoom}
  \setlength{\tabcolsep}{4pt}
  \begin{tabular}{rrr cccc}
    \toprule
    Codes $n$ & $k$ & $k/n$ & Mean, 10k$\to$500M & Steps with CI $>0$ & Min.\ up & $r$ \\
    \midrule
    1{,}024 & 10 & 1.0\% & 0.195$\to$0.263 & 6/6 & 22 & 0.88--0.93 \\
    2{,}048 & 10 & 0.5\% & 0.187$\to$0.257 & 6/6 & 24 & 0.89--0.93 \\
    2{,}048 & 20 & 1.0\% & 0.203$\to$0.269 & 6/6 & 25 & 0.87--0.92 \\
    4{,}096 & 10 & 0.24\% & 0.160$\to$0.240 & 5/6 & 16 & 0.92--0.94 \\
    4{,}096 & 41 & 1.0\% & 0.201$\to$0.265 & 6/6 & 25 & 0.89--0.92 \\
    8{,}192 & 10 & 0.12\% & 0.140$\to$0.231 & 6/6 & 25 & 0.91--0.93 \\
    8{,}192 & 82 & 1.0\% & 0.203$\to$0.271 & 6/6 & 24 & 0.91--0.93 \\
    15{,}933 & 10 & 0.06\% & 0.126$\to$0.230 & 6/6 & 22 & 0.90--0.92 \\
    15{,}933 & 159 & 1.0\% & 0.198$\to$0.264 & 6/6 & 24 & 0.91--0.93 \\
    \bottomrule
  \end{tabular}
\end{table}

\begin{table}[!htbp]
  \centering\small
  \caption{Number of neighbours $k$, PRH cohort, 1{,}024 codes, code vectors averaged over one 100{,}000-life sample.
  Columns give the mean calibrated mKNN at 10k and 500M, the size at which the mean peaks, the number of LLMs (of 12) that rise at every step, and $r$ with performance at the 1M model with the lower bound of its CI.}
  \label{tab:rev-ksweep}
  \setlength{\tabcolsep}{4pt}
  \begin{tabular}{r cccc c}
    \toprule
    $k$ & Mean, 10k$\to$500M & Peak & LLMs rising at every step & $r$ at 1M & Lower bound \\
    \midrule
    2 & 0.165$\to$0.236 & 500M & 7 & 0.12 & $-0.45$ \\
    3 & 0.178$\to$0.255 & 500M & 12 & 0.74 & 0.32 \\
    5 & 0.190$\to$0.268 & 500M & 12 & 0.76 & 0.18 \\
    10 & 0.209$\to$0.287 & 500M & 12 & 0.75 & 0.17 \\
    20 & 0.236$\to$0.308 & 500M & 12 & 0.90 & 0.71 \\
    30 & 0.255$\to$0.320 & 500M & 11 & 0.97 & 0.91 \\
    \bottomrule
  \end{tabular}
\end{table}

\FloatBarrier
\section{Registry data, life models and representation choices}
\label{app:data}
\subsection{Registry life histories}\label{app:lifedata}
The source corpus links administrative records for 10 million people in Denmark, spanning the 1970s through 2023.
Coverage begins at different dates across registries and varies with each person's observed history.
\citet{odgaard2026predictability} describe the registries and their linkage in detail.
The records describe five broad domains:
\begin{itemize}[leftmargin=*]
  \item \emph{Health}: hospital contacts and diagnoses, including ICD-10 codes; visits to general practitioners and other healthcare providers; and prescription medications classified by ATC codes.
  \item \emph{Education}: enrolment, qualifications and graduation, alongside school and higher-education grades, national tests, attendance and student wellbeing.
  \item \emph{Labour}: employment status, occupations and industries, earnings, income and labour-market support.
  \item \emph{Demographics}: births and deaths, family relationships, marital status, residential moves, immigration and emigration.
  \item \emph{Social/justice}: charges, legal decisions, victim records, imprisonment and parole, out-of-home placements, preventive social interventions and substance-use treatment.
\end{itemize}
Records from these sources are combined chronologically for each person.
A life history includes both dated events and periodic observations, such as annual income; these are different forms of registry information~\citep{dstregistertypes}.
Categorical values are represented by discrete tokens, and numerical quantities such as income are discretised into bins.
Age and calendar-year tokens place the observations in time.
An individual record can contribute several tokens, so predicting the next token includes learning relationships within records as well as across successive events.
For contextual-representation extraction, we use an analysis sample of 20{,}000 lives from the validation cohort (App.~\ref{app:split}).

\subsection{Life-model architecture and objective}\label{app:lifemodels}
The life models are decoder-only transformers trained on these token sequences.
A learned input table maps each token to a vector, which passes through a stack of transformer blocks.
Each block combines causal multi-head attention with a feed-forward network, using residual connections and layer normalisation; rotary position embeddings encode sequence order.
Causal attention lets a token use preceding observations in the sequence.
The output layer shares its weights with the input embedding table and predicts the next token, with cross-entropy as the training objective.
No event descriptions or text-model representations enter this training.

This architecture provides two ways to represent an event code.
Its \emph{static embedding} is its learned input vector, which is the same at every occurrence.
Its \emph{contextual representation} is a hidden state after a transformer block and depends on the preceding history.
We average these states over occurrences to obtain one contextual vector per code; the pooling and layer-selection procedures are detailed below.
Increasing model size changes the width of the vectors and the number of blocks.
The 10k, 100k, 1M, 3M and 10M models use (width, blocks) of $(16,3)$, $(64,2)$, $(128,5)$, $(256,4)$ and $(256,12)$, respectively.
The 100M and 500M models use $(768,14)$ and $(1{,}600,16)$ (App.~\ref{app:prhcohort}).

\subsection{Analysis vocabulary and training series}
The training vocabulary contains 23{,}657 tokens; the full comparison uses the 23{,}657 event codes with descriptions.
Filtering and description provenance are recorded in the supplementary data.
The 1{,}024-code primary sample is drawn from the contextual subset below.
Two larger analysis sets support the additional controls; because mKNN depends on the number of candidate neighbours, their absolute scores are not directly comparable with those on the 1{,}024-code sample:
\begin{itemize}[leftmargin=*]
  \item \emph{Full set}: all 23{,}657 event codes used for static alignment.
  \item \emph{Contextual subset}: 15{,}933 full-set codes occurring at least five times in the sample of 20{,}000 lives used to compute contextual vectors.
\end{itemize}
Description sources are Statistics Denmark's variable and classification documentation~\citep{dstmetadata,savcisens2024life2vec} and official WHO, ISCO and NACE titles.
The alternative-description control compares registry translations with distinct official titles on matched codes (App.~\ref{app:variants}).
The supplementary scaling comparison uses six sizes from 10k through 100M, with the three-epoch checkpoint of the 100M run (validation loss 1.181); a second 100k checkpoint supports the training comparisons below.
All seven sizes, including 500M, enter the primary neighbourhood and CKA comparisons and the lexical-baseline comparison.
Comparisons with description embedders select a life-model block while holding the text representation fixed; controls using a fixed life-model layer are labelled separately.
All life models use an 8{,}192-token training context.
We use each run's best-validation checkpoint.
Table~\ref{tab:runs} lists the primary checkpoints.
Seed replicates, the half-population runs and the width and depth controls were trained for three epochs with 120k tokens per update.

\subsection{Composition of the code sets}\label{app:rev-composition}
Table~\ref{tab:rev-composition} gives the domain composition of the primary 1{,}024 codes, the 15{,}933 contextual codes and the full set of 23{,}657 codes with descriptions.
The 1{,}024 codes come from 43 coding systems. The largest are ICD-10 diagnoses (322 codes), hospital specialties and services (176), ATC drug codes (63), education programmes (45) and three occupation and industry classifications (41--42 each).
Every domain with at least 50 codes (all except social, with 41) shows a size increase from 10k to 100M with a CI above zero, in both cohorts, so the trend does not come from a single domain.

\begin{table}[!htbp]
  \centering\small
  \caption{Domain composition of the code sets (share of codes).}
  \label{tab:rev-composition}
  \begin{tabular}{l ccc}
    \toprule
    Domain & 1{,}024 codes & 15{,}933 codes & 23{,}657 codes \\
    \midrule
    Health & 55.4\% & 53.7\% & 57.5\% \\
    Labour & 19.9\% & 20.8\% & 15.7\% \\
    Education & 14.9\% & 16.8\% & 19.2\% \\
    Demographics & 5.8\% & 4.5\% & 3.4\% \\
    Social & 4.0\% & 4.1\% & 4.1\% \\
    \midrule
    \bottomrule
  \end{tabular}
\end{table}

\subsection{Training, validation and optimisation}\label{app:split}
Training and validation use a person-level split: the training cohort holds 7.4 million individuals (12.6 billion tokens) and the validation cohort 2.4 million (4.2 billion tokens); the cohorts share no individual and span the same birth years, so the split is not temporal.
Validation loss, and with it checkpoint selection, is computed on the validation cohort.
All runs use AdamW ($\beta_1=0.9$, $\beta_2=0.999$) with weight decay $0.1$ on weight matrices and the embedding table, a peak learning rate of $3\times10^{-4}$ reached by linear warmup over the first 1.5 epochs and then held constant, dropout $0.1$ and 16-bit mixed precision.

\begin{table}[!htbp]
  \centering\small
  \caption{Primary life-model checkpoints. Updates per epoch are derived from the step count of the selected checkpoint; the 3M model used 180k tokens per update and the other runs 120k. }
  \label{tab:runs}
  \resizebox{\ifdim\width>\linewidth\linewidth\else\width\fi}{!}{\setlength{\tabcolsep}{4pt}
\begin{tabular}{lrrrrrrr}
  \toprule
  Size & Width & Blocks & Heads & Non-emb.\ params & Epochs (selected) & Updates/epoch & Val.\ loss \\
  \midrule
  10k & 16 & 3 & 2 & 10k & 5 (5) & 107k & 2.591 \\
  100k & 64 & 2 & 4 & 100k & 5 (4) & 107k & 1.726 \\
  1M & 128 & 5 & 4 & 1M & 5 (5) & 107k & 1.425 \\
  3M & 256 & 4 & 4 & 3M & 5 (4) & 71k & 1.330 \\
  10M & 256 & 12 & 4 & 10M & 5 (5) & 107k & 1.252 \\
  100M & 768 & 14 & 12 & 100M & 5 (4) & 109k & 1.176 \\
  500M & 1{,}600 & 16 & 25 & 500M & 3 (3) & 114k & 1.156 \\
  \bottomrule
\end{tabular}
}
\end{table}

\subsection{Life-model scale}\label{app:lifescale}
Supplementary controls use text embedders, models trained to embed descriptions rather than predict text.
The five core embedders are MiniLM-L6, nomic-embed-text-v1.5, gte-multilingual-base, Qwen3-Embedding-0.6B and gte-Qwen2-7B-instruct (hereafter 7B).
Contextual mKNN increases at every size step against nine text embedders: the five core models plus paraphrase-MiniLM-L3-v2, gte-Qwen2-1.5B and Qwen3-Embedding-4B/8B.
The trend survives selection-aware calibration for all five core embedders (App.~\ref{app:layers}).
Against 7B, raw contextual local alignment on the 15{,}933-code subset rises from $0.144$ at 10k to $0.288$ at 100M.
Static local alignment on the full 23{,}657-code set instead peaks at 3M ($0.203$), then reaches $0.187$ and $0.188$ at 10M and 100M.
The matched-code comparison below separates representation choice from code coverage.
In the primary comparison, training replicates at five sizes preserve the increasing trend in their means (App.~Fig.~\ref{fig:prhspread}); supplementary seed controls are described in App.~\ref{app:scalingdetail}.

\subsection{Supporting evidence across training populations}\label{sec:lifelife}
At the best block, life--life mKNN rises from $0.19$--$0.27$ for pairs involving the 10k model to $0.41$--$0.50$ among the 1M to 100M models; random models agree at $\leq0.004$.
Two 3M models trained on disjoint population halves reach $0.43$ static and $0.55$ in context, close to full-data versus half-data agreement ($0.43$ and $0.54$).
Shared training individuals are therefore unnecessary for this within-modality agreement.
The models share an architecture, objective and population source (App.~\ref{app:scalingdetail}).

\subsection{Population subsets}\label{app:rev-subsets}
The life models are trained on the whole population.
Here we change only the population over which code vectors are averaged, to women, men, people born before 1980 or people born in 1980 or later.
These vectors were computed inside Statistics Denmark, where codes seen in fewer than five people of a subset are set to zero before export.
Each subset is therefore compared with the same checkpoint averaged over everyone under the same zero mask, which is why levels differ slightly from Figure~\ref{fig:prhlocal}.
In every subset and both cohorts, mean alignment rises at every step with a CI above zero, and the correlation with performance has a CI above zero at every size (Table~\ref{tab:rev-subsets}).
Subset scores differ from their references by at most $0.004$.
The weakest steps are from 10M to 100M for people born from 1980 (10 of 12 and 19 of 25 LLMs rise) and, in the HellaSwag cohort, from 1M to 3M (21 to 25 of 25), which is also the weakest step of the references (20 to 24 of 25).

\begin{table}[!htbp]
  \centering\small
  \caption{Calibrated local alignment when code vectors are averaged over population subsets (life models 10k to 500M).
  Steps gives the size steps whose mean change has a CI above zero, Min.\ up the fewest LLMs rising at any step, and $r$ the range of the correlation with performance over sizes, with the lowest lower CI bound.}
  \label{tab:rev-subsets}
  \setlength{\tabcolsep}{4pt}
  \begin{tabular}{llcccc}
    \toprule
    Cohort & Subset & Mean, 10k$\to$500M & Steps & Min.\ up & $r$ (lowest bound) \\
    \midrule
    PRH & Women & 0.196$\to$0.265 & 6/6 & 12/12 & 0.82--0.92 (0.39) \\
        & Men & 0.193$\to$0.259 & 6/6 & 12/12 & 0.85--0.94 (0.54) \\
        & Born before 1980 & 0.173$\to$0.246 & 6/6 & 12/12 & 0.80--0.88 (0.37) \\
        & Born 1980 or later & 0.164$\to$0.223 & 6/6 & 10/12 & 0.88--0.95 (0.69) \\
    \midrule
    HellaSwag & Women & 0.183$\to$0.245 & 6/6 & 21/25 & 0.87--0.93 (0.75) \\
        & Men & 0.180$\to$0.237 & 6/6 & 23/25 & 0.89--0.94 (0.78) \\
        & Born before 1980 & 0.160$\to$0.223 & 6/6 & 25/25 & 0.89--0.93 (0.78) \\
        & Born 1980 or later & 0.152$\to$0.196 & 6/6 & 19/25 & 0.88--0.92 (0.75) \\
    \bottomrule
  \end{tabular}
\end{table}

\subsection{Seed variation and training}\label{app:scalingdetail}
The completed 100k seed pair differs by $0.0012$ in static mKNN and $0.0010$ in context on the full set and contextual subset.
On the 1{,}024-code sample of the primary comparison, the same two runs differ by $0.006$ on average across the 12 LLMs (App.~\ref{app:prhcohort}), so seed variation grows as the gallery shrinks.
These figures come from one size and one training recipe.
The $0.033$ gap between the original 100k checkpoints coincides with their batch-size difference.

Two 100k seed replicates share 35\% of their static neighbours, yet alignment with each of eight text embedders (the five core models, bge-small-en-v1.5 and Qwen3-Embedding-4B/8B) differs by at most $0.0014$ across both representations (median $0.0005$).
As in earlier embedding studies~\citep{wendlandt2018instability,antoniak2018stability,mehrer2020individual}, reproducible aggregate scores need not imply reproducible individual neighbours.

Across the six sizes of the supplementary series and the second 100k checkpoint, best-block alignment orders perfectly with predictive performance for all nine embedders (Spearman $1.00$ with negative validation loss; $0.71$ for the static table).
Within a single training run, the pattern is weaker.
Across 15 checkpoints saved every 20{,}000 steps of the 3M run, static mKNN approaches its peak by step 120{,}000 and then falls by $0.0009$ while validation loss continues to improve.
Training progress and cross-modal agreement therefore need not move together throughout a run.

\subsection{The 10k model and the loss fits}\label{app:rev-10k}
The 10k model is part of every size analysis. It was left out only of the linear fits of Figures~\ref{fig:capacity}b and~\ref{fig:capacitycka}b.
Across the runs of Figure~\ref{fig:capacity}, local alignment rises as validation loss falls from 10k to 100M (Spearman $-0.97$ to $-0.98$ in both cohorts).
A linear fit gives $r=-0.99$ from 100k and $-0.91$ to $-0.92$ when the 10k runs are included.
The 10k model lies above the line fitted from 100k ($0.209$ observed against $0.144$ predicted in the PRH cohort, $0.196$ against $0.139$ in the HellaSwag cohort). No other run is more than $0.005$ from this line.
Global alignment follows loss much less (Spearman about $-0.6$).

Two further 10k runs with different seeds reproduce the primary run.
To compare them, we mask in all three runs the 29 gallery codes that were too rare to export for the new runs, so the primary run scores slightly differently here than in Table~\ref{tab:rev-ci} ($0.204$ and $r=0.80$ in the PRH cohort, against $0.209$ and $0.72$).
The three runs agree within $0.004$ without restrictions, and their correlation with performance is $0.80$--$0.84$ (PRH) and $0.86$--$0.91$ (HellaSwag).
With neighbours from other coding systems only, all three score $0.003$--$0.011$, close to the null. Their correlation with performance is negative in the PRH cohort and changes sign between runs in the HellaSwag cohort.
This correlation ranks LLMs on scores that are all close to the null, so we do not interpret it at 10k. The 10k model learns little beyond coding-system structure.

\subsection{Width and depth at a fixed budget}\label{app:shape}
Both width and depth vary across the size series.
To separate them, we trained three shapes with the same 3M non-embedding parameters, each with three seeds: the reference 3M model (width 256, 4 blocks), a narrow and deep model (128, 16) and a wide and shallow model (512, 1).
All runs share the data, optimiser, 120k-token updates, 8{,}192-token context and three training epochs.
They match non-embedding parameters and training tokens, but not total parameters (the tied embedding table adds $23{,}657\times$ width) or compute.

\begin{table}[!htbp]
  \centering\scriptsize
  \caption{Width and depth controls under the primary protocol (PRH cohort, 1{,}024 codes, best layer pair, 200 permutations).
  Calibrated scores are means over LLMs and runs; parentheses give the range of run means; $r$ is the Pearson correlation with language performance, averaged over runs.
  Total parameters count the tied embedding table once.
  All runs train for three epochs on identical data.}
  \label{tab:shape}
  \resizebox{\ifdim\width>\linewidth\linewidth\else\width\fi}{!}{\begin{tabular}{llcrrlrrr}
\toprule
& & & & & \multicolumn{2}{c}{mKNN} & \multicolumn{2}{c}{RBF CKA} \\
\cmidrule(lr){6-7}\cmidrule(lr){8-9}
Non-emb. & Width$\times$blocks & Runs & Total & Val.\ loss & Calibrated & $r$ & Calibrated & $r$ \\
\midrule
3M & 256$\times$4 (reference) & 3 & 9M & 1.342 & .267 (.263--.270) & .85 & .518 & .31 \\
 & 128$\times$16 & 3 & 6M & 1.334 & .265 (.262--.269) & .87 & .491 & .01 \\
 & 512$\times$1 & 3 & 15M & 1.452 & .232 (.227--.235) & .75 & .459 & .08 \\
\midrule
13M & 256$\times$16 & 3 & 18M & 1.248 & .273 (.272--.273) & .90 & .497 & .54 \\
 & 512$\times$4 & 1 & 24M & 1.263 & .274 & .85 & .522 & .62 \\
\midrule
0.8M & 128$\times$4 & 1 & 3M & 1.456 & .254 & .72 & .486 & $-$.14 \\
 & 256$\times$1 & 1 & 6M & 1.553 & .224 & .73 & .444 & .08 \\
\bottomrule
\end{tabular}
}
\end{table}

At the 3M budget, depth has little effect: the 16-block model matches the reference in calibrated mKNN (difference $-0.0015$, against run ranges of $0.007$) at a slightly lower validation loss (Table~\ref{tab:shape}).
The single-block model has a higher loss ($+0.110$) and aligns less ($-0.034$); for every one of the 12 LLMs, each of its runs scores below each reference run.
Width does not explain the gap.
The widest model aligns least; projecting every life candidate onto 128 principal components leaves the three shapes at $0.270$, $0.270$ and $0.241$; and restricting the reference to single blocks without concatenation leaves a raw gap of $0.026$.
A different 20{,}000-life extraction sample lowers every run's score by $0.006$--$0.017$ and preserves these comparisons (single-block gap $-0.038$, deep minus reference $+0.001$).
In the one-axis variants, 16 blocks of width 256 and 4 blocks of width 512 align equally at 13M, whereas at 0.8M the single-block model again aligns less.
The association with language performance remains positive for every shape ($r=0.72$--$0.90$).

Across all 25 runs trained for three epochs, calibrated mKNN increases as validation loss falls (Spearman $0.92$ with negative validation loss), so local alignment tracks predictive performance more closely than parameter count or shape.
Single-block models are the exception: at validation losses of $1.44$--$1.46$, the single-block 3M model aligns $0.02$--$0.03$ below the 1M and 128$\times$4 models.
Because most one-axis shapes have a single seed, we treat this depth effect as suggestive.
Global alignment (RBF CKA) depends more strongly on shape.
Calibrated RBF CKA ranks the reference above the deep and wide models, even after the 128-component projection ($0.512$, $0.494$ and $0.464$).
Its correlation with language performance falls from $0.31$ for the reference to $0.01$ for the deep model at nearly equal loss, so the sign changes of this association across the size series (Section~\ref{sec:p3}) are not a function of size alone.

\subsection{Layer selection and calibration}\label{app:layers}
Text embedders receive each description with their published prefix and pooling conventions (for example the instruction prefix for nomic, and mean or last-token pooling otherwise), without truncation and in half precision.
For the supplementary best-block comparisons, each metric scores all life-model blocks against a fixed text representation and selects its own maximum.
Final layer normalisation is applied to each block output before averaging over occurrences in the same 20{,}000 lives.
The cohort comparisons additionally search language-model layers and concatenated candidates.
mKNN selects the first life-model block at all six sizes for each of the nine embedders; CKA can select a different block.

Calibration repeats the selection inside every permutation: the same 200 permutations are applied to every block, and the observed maximum is calibrated against the null maximum.
Relative to calibrating only the selected block, this changes mKNN by at most $0.00005$ and CKA by $0.0012$.
Calibrated mKNN increases at every size step for all five core embedders.
Table~\ref{tab:bestblockscaling} gives the raw and calibrated scores against 7B; calibration changes them little.
Calibrated CKA against 7B ranges from $0.47$ to $0.59$ and peaks at 10M.

\begin{table}[!htbp]
  \centering\small
  \caption{Best-block local alignment (mKNN) with gte-Qwen2-7B-instruct on the 15{,}933-code contextual subset. Calibration repeats life-block selection in each of 200 permutations.}
  \label{tab:bestblockscaling}
  \begin{tabular}{lrr}
    \toprule
    Life model & Raw mKNN & Calibrated mKNN \\
    \midrule
    10k & 0.144 & 0.143 \\
    100k & 0.205 & 0.204 \\
    1M & 0.244 & 0.244 \\
    3M & 0.266 & 0.265 \\
    10M & 0.268 & 0.268 \\
    100M & 0.288 & 0.288 \\
    \bottomrule
  \end{tabular}
\end{table}

Table~\ref{tab:contextual} compares mKNN and linear CKA, holding the 15{,}933 codes fixed when comparing static embeddings with contextual vectors.
Static embeddings align more closely in mKNN for every core text embedder (7B: $0.292$ static vs.\ $0.266$ contextual); contextual vectors align more closely in CKA.

\begin{table}[!htbp]
  \centering\small
  \caption{Contextual vectors vs.\ static embeddings of the 3M model (raw mKNN and linear CKA per embedder on the identical 15{,}933-code subset; contextual values at each metric's best block).}
  \label{tab:contextual}
  \resizebox{\ifdim\width>\linewidth\linewidth\else\width\fi}{!}{\begin{tabular}{lcccc}
\toprule
Text embedder & \multicolumn{2}{c}{mKNN$_{k=10}$ (raw)} & \multicolumn{2}{c}{CKA (raw)} \\
 & Static & Contextual & Static & Contextual \\
\midrule
MiniLM 33M & 0.248 & 0.226 & 0.297 & 0.472 \\
nomic 137M & 0.265 & 0.241 & 0.316 & 0.528 \\
gte-multi 305M & 0.257 & 0.233 & 0.329 & 0.551 \\
Qwen3 0.6B & 0.262 & 0.236 & 0.348 & 0.566 \\
gte-Qwen2 7B & 0.292 & 0.266 & 0.373 & 0.576 \\
\bottomrule
\end{tabular}
}
\end{table}

\subsection{Fixed layers and static embeddings}\label{app:rev-scope}
Our claim, as in \citet{huh2024prh} and \citet{groger2026aristotelian}, concerns the best-agreeing pair of representations within each pair of models. The permutation calibration repeats this search and so removes its chance advantage.
Table~\ref{tab:rev-scope} compares it with a pair fixed in advance (the middle LLM layer and the last life-model block) and with the life model's static input embeddings.
With fixed layers the size trend remains in both cohorts, and every LLM rises at every step from 100k to 500M (9 of 12 and 18 of 25 from 10k to 100k).
The correlation with performance weakens. In the PRH cohort its CI includes zero at every size, while in the HellaSwag cohort it stays at $0.66$--$0.72$.
The registry models' static embeddings, which represent each code without context, do not rise with size.
The scaling claim of the paper therefore concerns contextual representations.

\begin{table}[!htbp]
  \centering\small
  \caption{Calibrated local alignment for three choices of representation (mean over LLMs, with $r$ with performance in parentheses for the two contextual rows).}
  \label{tab:rev-scope}
  \setlength{\tabcolsep}{3.5pt}
  \resizebox{\linewidth}{!}{%
  \begin{tabular}{ll ccccccc}
    \toprule
    Cohort & Representation & 10k & 100k & 1M & 3M & 10M & 100M & 500M \\
    \midrule
    PRH & Best pair (paper) & 0.209 (0.72) & 0.226 (0.77) & 0.261 (0.81) & 0.268 (0.87) & 0.275 (0.89) & 0.282 (0.88) & 0.287 (0.88) \\
        & Fixed pair & 0.188 ($-0.08$) & 0.190 (0.11) & 0.224 (0.43) & 0.232 (0.43) & 0.241 (0.52) & 0.257 (0.52) & 0.264 (0.51) \\
        & Static life embeddings & 0.214 & 0.236 & 0.231 & 0.247 & 0.219 & 0.217 & 0.233 \\
    \midrule
    HellaSwag & Best pair (paper) & 0.196 (0.88) & 0.210 (0.92) & 0.240 (0.92) & 0.245 (0.92) & 0.250 (0.93) & 0.258 (0.92) & 0.263 (0.93) \\
        & Fixed pair & 0.163 (0.66) & 0.165 (0.67) & 0.192 (0.72) & 0.199 (0.71) & 0.205 (0.72) & 0.219 (0.72) & 0.223 (0.72) \\
        & Static life embeddings & 0.199 & 0.217 & 0.210 & 0.225 & 0.196 & 0.195 & 0.217 \\
    \bottomrule
  \end{tabular}}
\end{table}

Static alignment depends on depth more than on size.
Table~\ref{tab:rev-staticdepth}a scores the static embeddings of the width and depth controls of App.~\ref{app:shape}.
At every width, static alignment falls as blocks are added. At a fixed number of blocks, it changes little with width and does not rise consistently.
The size series mixes depths, with 12 and 14 blocks at 10M and 100M against 2 to 5 blocks below, which is why its static alignment peaks at 3M.
Panel~b gives the static embeddings of the MIMIC-IV models, which all have four blocks (App.~\ref{app:rev-mimic}).

\begin{table}[!htbp]
  \centering\small
  \caption{Calibrated local alignment (mKNN) of the life models' static input embeddings, mean over LLMs.
  (a) Registry models by depth and width (PRH cohort, mean over runs, models of Table~\ref{tab:shape}).
  (b) MIMIC-IV models, all with four blocks, with the contextual vectors of Table~\ref{tab:rev-mimic} for comparison.}
  \label{tab:rev-staticdepth}
  \setlength{\tabcolsep}{4pt}
  \resizebox{\linewidth}{!}{%
  \begin{tabular}[t]{l ccc}
    \toprule
    \multicolumn{4}{l}{(a) Registry, PRH cohort} \\
    \midrule
    & \multicolumn{3}{c}{Width} \\
    \cmidrule(lr){2-4}
    Blocks & 128 & 256 & 512 \\
    \midrule
    1 & 0.257 & 0.263 & 0.269 \\
    4 & 0.237 & 0.247 & 0.242 \\
    16 & 0.213 & 0.216 & -- \\
    \bottomrule
  \end{tabular}
  \qquad
  \begin{tabular}[t]{rr cc cc}
    \toprule
    \multicolumn{6}{l}{(b) MIMIC-IV, four blocks} \\
    \midrule
    & & \multicolumn{2}{c}{PRH cohort (12)} & \multicolumn{2}{c}{HellaSwag cohort (25)} \\
    \cmidrule(lr){3-4}\cmidrule(lr){5-6}
    Width & Params & Static & Contextual & Static & Contextual \\
    \midrule
    64 & 0.26M & 0.113 & 0.145 & 0.108 & 0.141 \\
    96 & 0.59M & 0.122 & 0.160 & 0.119 & 0.156 \\
    160 & 1.6M & 0.116 & 0.174 & 0.113 & 0.169 \\
    224 & 3.2M & 0.139 & 0.187 & 0.134 & 0.181 \\
    384 & 9.4M & 0.164 & 0.197 & 0.158 & 0.193 \\
    544 & 18.9M & 0.179 & 0.206 & 0.172 & 0.199 \\
    704 & 31.7M & 0.189 & 0.227 & 0.182 & 0.219 \\
    \bottomrule
  \end{tabular}}
\end{table}

\FloatBarrier
\section{Wording and coding-category controls}
\label{app:variants}
These controls test how much agreement can be explained by description wording and coding categories.
We compare lexical baselines with learned text representations, examine neighbours that the baselines miss, and change the descriptions and allowed neighbour categories.

\subsection{Neighbours that wording does not predict}\label{app:nonobvious}
Each code enters a life model as an atomic token with its own embedding row.
The model cannot read its description or code prefix.
In the 18.9 million events of the local registry sample, no event records a code together with a parent code, and none mixes domains.
Agreement with wording or code hierarchies must therefore be learned from histories.
Trained life models align with both the character TF-IDF baseline and the identifier hierarchy (Table~\ref{tab:lexdiscovery}); untrained models stay near the null ($0.003$--$0.013$).

Language models read the descriptions directly, so wording can explain part of their neighbourhoods.
Averaged over layers, a quarter to two fifths of an LLM's neighbours are also TF-IDF neighbours.
This fraction reaches about half in the most lexical layer; untrained LLMs with the same tokenisers already reach $34$--$37\%$.
For each query, we split the LLM's ten neighbours into those among its ten TF-IDF neighbours and those outside that set.
We then measure the fraction of each group also found among the life model's ten neighbours.
Calibration repeats the layer search in each of 200 permutations, as in the primary comparison.
Because the groups depend on the LLM, each model receives its own recovery score.

Recovery increases with life-model size in both groups (Table~\ref{tab:nonobvious}).
TF-IDF neighbours are recovered more often, while neighbours that TF-IDF misses show larger proportional gains.
For the latter group, raw recovery in the PRH cohort rises from $14.9\%$ at 10k to $20.6\%$ at 100M, compared with $1.2\%$ under the permutation null.
The corresponding recovery rate for untrained LLMs is about $7\%$ at every life-model size.

We further exclude pairs sharing a content-word stem, or find neighbours after regressing LLM similarities on character and word TF-IDF and code-hierarchy indicators.
These stricter controls retain positive associations with language performance in both cohorts.
In the HellaSwag cohort, recovery of TF-IDF neighbours instead correlates negatively with performance at every life-model size.
The positive HellaSwag association thus comes from neighbours that TF-IDF does not predict.

Table~\ref{tab:nonobviousexamples} illustrates shared neighbours with no content word in common: drugs with the same indication, related diagnoses, and an occupation linked to its industry.
There are 308 such pairs that TF-IDF misses but that are neighbours in both the 10k model and at least 9 of the 12 LLMs of the PRH cohort; at 100M there are 457.

\begin{table}[!htbp]
  \centering\small
  \caption{Life-model agreement with LLM neighbourhoods, by how predictable the neighbours are from wording (1{,}024 codes, best layer pair, 200 permutations repeating the search).
  Calibrated scores averaged over the LLMs of each cohort; $r$: range from 10k to 100M of the pooled Pearson correlation with language performance (OpenWebText $1-$bits per byte, HellaSwag accuracy).
  Neighbours not identified by TF-IDF make up $59$--$76\%$ of an LLM's neighbours; those that also share no content word with the query make up $41$--$61\%$.
  Residual: neighbours after regressing each LLM's cosine similarities, query by query, on character and word TF-IDF similarity (and on indicators of the code hierarchy).}
  \label{tab:nonobvious}
  \footnotesize\setlength{\tabcolsep}{2.4pt}
  \begin{tabular}{lcccccccc}
  \toprule
  & \multicolumn{4}{c}{PRH cohort (12 LLMs)} & \multicolumn{4}{c}{HellaSwag cohort (25 LLMs)} \\
  \cmidrule(lr){2-5}\cmidrule(lr){6-9}
  LLM neighbours scored & 10k & 100M & Growth & $r$ & 10k & 100M & Growth & $r$ \\
  \midrule
  TF-IDF neighbours & $0.337$ & $0.442$ & $+31\%$ & $0.69$--$0.88$ & $0.362$ & $0.466$ & $+29\%$ & $-0.35$ to $-0.09$ \\
  All neighbours & $0.209$ & $0.282$ & $+35\%$ & $0.72$--$0.89$ & $0.196$ & $0.258$ & $+32\%$ & $0.88$--$0.93$ \\
  Not identified by TF-IDF & $0.137$ & $0.194$ & $+42\%$ & $0.77$--$0.92$ & $0.117$ & $0.160$ & $+36\%$ & $0.89$--$0.92$ \\
  \quad and no shared content word & $0.116$ & $0.172$ & $+48\%$ & $0.83$--$0.94$ & $0.092$ & $0.133$ & $+43\%$ & $0.90$--$0.92$ \\
  Residual, TF-IDF & $0.086$ & $0.127$ & $+48\%$ & $0.96$--$0.98$ & $0.070$ & $0.099$ & $+41\%$ & $0.96$--$0.97$ \\
  Residual, TF-IDF and hierarchy & $0.023$ & $0.048$ & $+110\%$ & $0.95$--$0.96$ & $0.014$ & $0.031$ & $+121\%$ & $0.89$--$0.92$ \\
  \bottomrule
  \end{tabular}
\end{table}

\begin{table}[!htbp]
  \centering\scriptsize
  \caption{Shared neighbours that wording does not predict: the two descriptions share no content word and are not TF-IDF neighbours.
  Upper block: the codes are neighbours both in the life model and in at least 9 of the 12 PRH-cohort LLMs; From gives the smallest life model from which this holds at every larger size up to 100M, and none of the listed pairs meets this criterion for the 10k model.
  Lower block: further pairs from different coding systems that are neighbours in the 100M life model and LLaMA-65B; the pairs marked $^\dagger$ also meet this criterion.
  Descriptions from Statistics Denmark's documentation.}
  \label{tab:nonobviousexamples}
  \begin{tabular}{>{\raggedright\arraybackslash}p{0.38\linewidth}>{\raggedright\arraybackslash}p{0.38\linewidth}l}
  \toprule
  Code & Shared neighbour & From \\
  \midrule
  \multicolumn{3}{l}{\emph{Life model and at least 9 of the 12 PRH-cohort LLMs}} \\
  Proton pump inhibitors, lansoprazole & H2-receptor antagonists, ranitidine & 100k \\
  Microvascular angina & Atherosclerotic heart disease & 100k \\
  Clinically assessed angina pectoris & ST-elevation acute myocardial infarction & 100k \\
  Early retirement pension (labour-market status)$^\dagger$ & Integration benefit (social benefit) & 100k \\
  Migraine with complication & Cluster headache syndrome & 1M \\
  Primary hyperparathyroidism & Hypocalcemia NOS & 1M \\
  Ovulation stimulants, synthetic, clomifene & Gonadotropins, urofollitropin & 1M \\
  Type 2 diabetes with coma & Hyperglycemia NOS & 1M \\
  Brickworks (industry, earlier classification)$^\dagger$ & Concrete-goods factories (industry) & 1M \\
  Pyonephrosis & Postrenal uremia & 10M \\
  Monoclonal gammopathy of undetermined significance & Hypogammaglobulinemia NOS & 100M \\
  Weaving- and knitting-machine operators (occupation)$^\dagger$ & Production of pullovers, cardigans etc.\ (industry) & 100M \\
  \midrule
  \multicolumn{3}{l}{\emph{Across coding systems, 100M life model and LLaMA-65B}} \\
  Retinal detachment without treatment (diagnosis) & Ophthalmology service, fluorescein angiography (hospital service) & \\
  Magnesium, magnesium citrate (prescription) & Hypocalcemia NOS (diagnosis) & \\
  Shipping industry, ferry and passenger transport (industry) & Travel and tourist agencies (industry, earlier classification) & \\
  Transport clerks (occupation) & Travel agency work (occupation, later classification) & \\
  \bottomrule
  \end{tabular}
\end{table}

\subsection{Scaling beyond the lexical baseline}
\begin{figure}[!htbp]
  \centering
  \includegraphics[width=\linewidth]{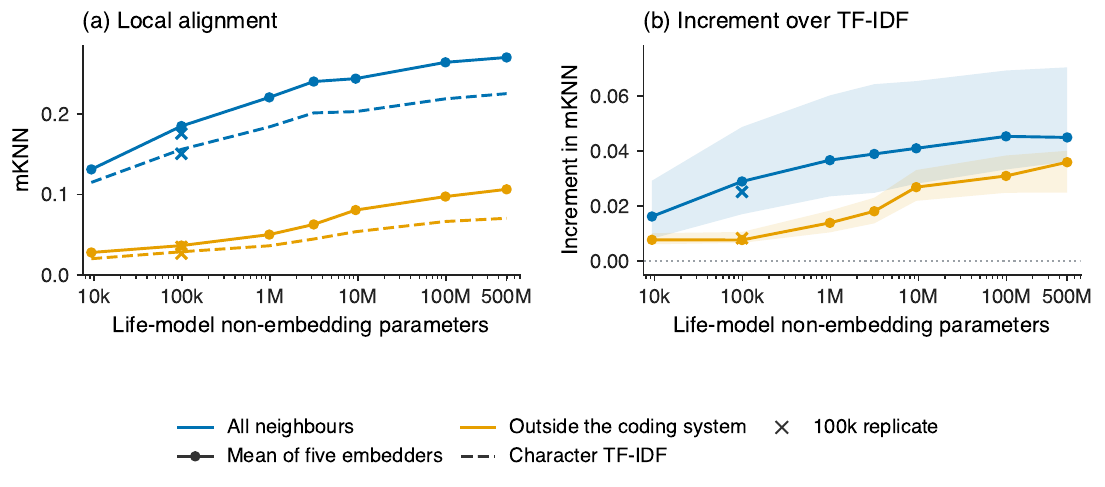}
  \caption{Scaling of contextual vectors at the best block beyond character TF-IDF on the 15{,}933 codes of the contextual subset ($k=10$).
  (a) Mean life--text local alignment across five core embedders (solid) and life--TF-IDF local alignment (dashed), with all neighbours or with neighbours restricted to other coding systems.
  (b) Their difference; shading spans the five embedder-specific increments.
  Crosses mark the 100k batch-size replicate.}
  \label{fig:lexicalmain}
\end{figure}

We subtract life--TF-IDF local alignment from life--text local alignment on the 15{,}933 codes of the contextual subset, using description-only inputs (character TF-IDF fitted on the same descriptions) and identical neighbour restrictions in every space: all neighbours, or neighbours outside the query's coding system (43 systems; Fig.~\ref{fig:lexicalmain}).
At the best mKNN block, the increment is larger at 100M than at 10k and at 10M for every core embedder under both restrictions, and it rises at every step from 10k to 100M for seven of the ten embedder--restriction curves.
Averaged across embedders, it grows from $0.016$ to $0.045$ with all neighbours and from $0.008$ to $0.031$ outside the coding system between 10k and 100M; at 500M it is $0.045$ and $0.036$.
We estimate uncertainty by resampling query groups defined by coding system and 3-character code prefix (2{,}000 paired bootstrap resamples).
The neighbour graphs and trained models remain fixed, so the intervals describe variation across code groups only.
The 10k-to-100M changes are $0.029$ with a 95\% interval of $[0.024,0.034]$ for all neighbours and $0.023$ $[0.020,0.027]$ outside the coding system.
The smaller 10M-to-100M changes are $0.004$ $[0.002,0.007]$ and $0.004$ $[0.002,0.006]$, respectively.
Static increments instead peak at 3M for seven of the ten curves.

\subsection{Results at each life-model size}
Table~\ref{tab:lexdiscovery} gives the baseline and neighbourhood-recovery scores at all seven sizes on the primary 1{,}024 codes.
The identifier hierarchy uses domain, coding system and shared code prefix.
The LLM rows average over the PRH cohort, using the neighbour groups and calibration defined above.
Scores improve little from 100M to 500M.
The lower block of Table~\ref{tab:nonobviousexamples} gives further examples shared by the 100M life model and LLaMA-65B across coding systems, with no shared content word and no TF-IDF neighbour match.

\begin{table}[!htbp]
  \centering\small
  \caption{Structure learned beyond wording on the 1{,}024 codes of the primary comparison (calibrated scores; LLM rows are means over the 12 PRH-cohort LLMs).
  The first two rows compare life-model neighbours with neighbours defined by the descriptions' character TF-IDF and by the identifier hierarchy; the other rows give, for each LLM's ten neighbours of a code, the fraction the life model also has, split by whether the TF-IDF baseline predicts them.}
  \label{tab:lexdiscovery}
  \resizebox{\ifdim\width>\linewidth\linewidth\else\width\fi}{!}{\setlength{\tabcolsep}{4pt}
\begin{tabular}{lrrrrrrr}
\toprule
& 10k & 100k & 1M & 3M & 10M & 100M & 500M \\
\midrule
Life model vs.\ description TF-IDF & .159 & .169 & .190 & .193 & .203 & .209 & .210 \\
Life model vs.\ identifier hierarchy & .256 & .289 & .319 & .335 & .334 & .340 & .346 \\
\midrule
LLM neighbours predicted by TF-IDF & .337 & .367 & .416 & .417 & .431 & .442 & .446 \\
LLM neighbours not predicted by TF-IDF & .137 & .148 & .174 & .184 & .187 & .194 & .197 \\
\quad and sharing no content word & .116 & .135 & .156 & .163 & .167 & .172 & .174 \\
Similarity after removing TF-IDF & .086 & .101 & .112 & .120 & .125 & .127 & .130 \\
\bottomrule
\end{tabular}
}
\end{table}

\subsection{Word and character patterns}
Table~\ref{tab:bridge} separates surface-pattern controls from learned embeddings.
Random 300-dimensional word-vector averages encode word overlap; word and character TF-IDF use exact sparse cosine neighbours (SVD-300 for CKA).
GloVe and Model2Vec are learned static baselines.
Description-only character $n$-grams reach mKNN $0.157$ with the static life table and $0.148$ with final-block contextual vectors.
The core contrastive embedders reach $0.176$--$0.203$ and $0.165$--$0.193$, respectively.
This input-form control uses the final block throughout; the scaling control above selects the best mKNN block.
Identifier-only character patterns reach static mKNN $0.187$, illustrating the alignment available directly from code prefixes.
Adding identifiers raises scores for both learned embedders and surface-pattern controls, without increasing the learned models' advantage.

\subsection{Across-category agreement}
Restricting candidate neighbours among the 7{,}206 ICD-10 codes tests how much agreement extends across the specified taxonomy groups.
Excluding the query's 3-character category lowers description-based life--text mKNN from $0.17$--$0.20$ to $0.09$--$0.11$; excluding its chapter lowers it to $0.06$--$0.08$.
Character TF-IDF falls from $0.146$ to $0.068$ and $0.039$.
The learned embedders retain an advantage under both restrictions.
Identifier-only agreement falls much more strongly, to $0.003$--$0.04$ outside categories and $0.001$--$0.002$ outside chapters.

\subsection{Alternative wording and language}
On 5{,}076 codes whose unique official WHO, ISCO or NACE title differs from the registry translation, the official titles align at least as well for all seven tested embedders and both life representations, and stripping ICD boilerplate changes static mKNN by at most $0.006$.
Two multilingual embedders also align above chance with the original Danish descriptions.
Calibrating against within-ICD shuffles that preserve chapters retains $97$--$98\%$ of ICD alignment for MiniLM and 7B, and shuffles that preserve 3-character categories retain $44$--$47\%$, so coding categories account for substantial agreement even though cross-category local alignment remains.

\begin{table}[!htbp]
  \centering\small
  \caption{Local alignment (mKNN) of the 3M life model with each text input: surface-pattern controls (random word-vector averages and exact sparse TF-IDF neighbours), learned static embedders and five core contrastive embedders.
  ``Static'' and ``contextual'' refer to the life table and fixed final-block contextual vectors, using the full set and contextual subset respectively; the text features are fixed.
  Description-only inputs are the primary comparison.
  The strong identifier-only character baseline motivates the category restrictions in the text.
  Random floors: $0.000$ (static) / $0.003$ (contextual).}
  \label{tab:bridge}
  \resizebox{\ifdim\width>\linewidth\linewidth\else\width\fi}{!}{\begin{tabular}{lccccccc}
\toprule
Text representation & \multicolumn{2}{c}{Identifier} & \multicolumn{2}{c}{Description} & \multicolumn{2}{c}{Identifier + description} \\
 & Static & Contextual & Static & Contextual & Static & Contextual \\
\midrule
word overlap (random word vectors) & 0.014 & 0.031 & 0.133 & 0.133 & 0.134 & 0.141 \\
TF-IDF word & 0.017 & 0.031 & 0.141 & 0.134 & 0.150 & 0.150 \\
TF-IDF char 3--5-gram & 0.187 & 0.171 & 0.157 & 0.148 & 0.194 & 0.186 \\
\midrule
GloVe-300d average & 0.021 & 0.044 & 0.146 & 0.152 & 0.152 & 0.167 \\
Model2Vec potion-8M & 0.145 & 0.155 & 0.160 & 0.153 & 0.193 & 0.191 \\
\midrule
MiniLM 33M & 0.182 & 0.191 & 0.176 & 0.165 & 0.193 & 0.191 \\
nomic 137M & 0.179 & 0.195 & 0.187 & 0.176 & 0.207 & 0.206 \\
gte-multi 305M & 0.097 & 0.120 & 0.180 & 0.169 & 0.208 & 0.199 \\
Qwen3 0.6B & 0.192 & 0.198 & 0.183 & 0.175 & 0.215 & 0.211 \\
gte-Qwen2 7B & 0.171 & 0.182 & 0.203 & 0.193 & 0.226 & 0.224 \\
\bottomrule
\end{tabular}
}
\end{table}

\FloatBarrier
\section{Chance calibration and measurement sensitivity}
\label{app:controls}
Calibration asks how much alignment exceeds a specified null; changing the gallery or kernel asks how sensitive the result is to the measurement choice.

For the five core embedders, calibrated mKNN with the reference 3M model is $0.175$--$0.203$ in the static full-set comparison.
On the contextual subset it is $0.225$--$0.265$ at the selected block and $0.164$--$0.192$ at the final block.
The latter values belong to the fixed-layer controls, not the best-block comparison in Table~\ref{tab:contextual}.

\subsection{Kernel alignment}
Global alignment uses centred kernel alignment with a Gaussian kernel~\citep{kornblith2019cka}.
It converts distances between pairs of events into similarities, $K_{ij}=\exp[-\|x_i-x_j\|^2/(2\sigma^2)]$ in one space and $L_{ij}$ analogously in the other.
With the centred matrices $K_c=HKH$ and $L_c=HLH$, where $H=I_N-\mathbf{1}\mathbf{1}^{\top}/N$ and $\mathbf{1}$ is the vector of $N$ ones,
\begin{equation}
\mathrm{RBF\ CKA}(X,Y)=
\frac{\sum_{i,j}(K_c)_{ij}(L_c)_{ij}}
{\sqrt{\sum_{i,j}(K_c)_{ij}^{2}}\sqrt{\sum_{i,j}(L_c)_{ij}^{2}}}.
\label{eq:rbfcka}
\end{equation}
The numerator measures agreement between the centred similarities, and the denominator normalises for the magnitude of each matrix.
We use $\sigma=1$ on row-normalised features and retain the kernel diagonals.
The bandwidth sets which distances contribute most; linear CKA and smaller bandwidths are examined below.

\subsection{Calibration and interpretation}
For $K$ row permutations, we use the $\lceil(1-\alpha)(K+1)\rceil$th order statistic of the observed score together with the $K$ null scores, with $\alpha=0.05$.
The add-one right-tail permutation value is $p=(1+\#\{s^{(k)}\geq s\})/(K+1)$; full-set analyses use $K=1{,}000$ permutations, so its minimum is $1/1001$ there, and $1/201$ for the layer and bandwidth controls.
These are per-comparison values.
The permutation scheme specifies the null: unrestricted shuffles test correspondence across the whole vocabulary, whereas within-category shuffles test residual correspondence conditional on the chosen categories.
Validity requires exchangeability under that scheme; neither null isolates learning from shared wording or taxonomy by itself.

For the 7B text representation ($d=3584$), calibrated linear CKA is $0.281$ at $n=1{,}000$ and $0.280$ at $n=23{,}657$, while the null mean falls from $0.098$ to $0.003$; calibrated mKNN instead increases with gallery size at fixed $k=10$, which is why size comparisons hold the gallery and $k$ fixed.
CKA therefore stays above the null across the tested sample-size range, including $n<d$; Section~\ref{sec:p3} examines its trend with capability.

\subsection{Why width and layer search matter}
The confounders in \citet{groger2026aristotelian} can arise without learned structure.
For fixed $n$, independent Gaussian representations with row-normalised embeddings have Gram matrices $G_X,G_Y\to I_n$ as both widths increase.
Writing $H=I_n-\mathbf{1}\mathbf{1}^{\top}/n$, their centred matrices both approach $H$, so biased linear CKA approaches one.
In contrast, independent exchangeable neighbour sets satisfy $\mathbb{E}[\mathrm{mKNN}]=k/(n-1)$, irrespective of width.
With 128 observations, 200 independent repetitions and widths 16--1{,}024, mean raw linear CKA rises from $0.113$ to $0.890$; RBF CKA ($\sigma=1$) rises from $0.250$ to $0.960$, while mKNN stays near $10/127$.
Mean calibrated scores remain below $0.001$ (199 permutations per repetition).

Layer search introduces a separate effect: the maximum cannot decrease when candidate pairs are added.
At width 64, searching eight Gaussian representations per space gives 64 pairs; within-space correlation is $0.5$ before normalisation, and the two spaces are independent.
Calibrating only the winning pair yields positive scores in $73.5\%$, $64.0\%$ and $88.0\%$ of repetitions for linear CKA, RBF CKA and mKNN.
Repeating the search inside each permutation reduces these fractions to $4.5\%$, $4.5\%$ and $5.5\%$.
These controls explain the calibration procedure; they do not measure how much architecture contributes to the trained-model trend, which the trained width and depth controls address (App.~\ref{app:shape}).

\subsection{Bandwidth and local distances}
A median-bandwidth RBF kernel retains calibrated CKA near $0.28$ for static life embeddings versus 7B, but does not isolate very close neighbours.
At $0.2$ times each space's median pairwise distance, RBF CKA falls from a raw score of $0.521$ to a calibrated score of $0.0008$ on a 4{,}000-token subsample of the full set (200 permutations; text--text pairs retain $0.1$--$0.3$ and random tables $0$ at the same bandwidth).
This effect is very small, although its per-comparison permutation value is $p=1/201$.
On a matched subsample of the contextual subset, static embeddings and contextual vectors retain $0.055$ and $0.084$, respectively.
Fine-scale distance agreement is thus strongly attenuated and depends on coverage and representation.
These bandwidths are defined relative to each space's median distance and differ from the fixed bandwidth in the primary RBF comparison. The sensitivity to code coverage prevents a general claim that local-distance agreement vanishes.

Sweeping $k$ from 1 to 500 on matched contextual-subset codes preserves the static embeddings' advantage over contextual vectors, although absolute local alignment and the random baseline change with $k$.

\subsection{Random-initialisation floor}\label{app:floor}
Untrained transformers are run over the same lives and pooled by code, so this control includes structure introduced by the input sequences and the averaging procedure.
Across the three tested shapes, their mean mKNN with the eight text embedders of App.~\ref{app:scalingdetail} is $0.001$--$0.003$, compared with $0.121$--$0.181$ for the corresponding trained models at the final block.
Random life models share at most $0.004$ mKNN with one another and $0.006$ with trained life models.
Training therefore adds substantial local alignment beyond this architecture-and-input baseline.

\subsection{What global alignment measures}\label{app:rev-global}
The 12 PRH-cohort LLMs come from three families, so a pooled correlation across them largely compares families.
With family means removed, calibrated CKA correlates with performance at $r=-0.72$ to $+0.03$ from 10k to 500M (exact within-family permutation test, $p=0.016$ and $0.033$ at 10k and 100k, where it is negative, and $p\geq0.18$ from 1M).
Without BLOOMZ, the lowest-performing family and the only multitask-finetuned one, it is $-0.82$ to $-0.96$ at every size.
The change of sign of the pooled correlation (App.~Table~\ref{tab:prhtrends}) is therefore a contrast between BLOOMZ and the two LLaMA families that changes with life-model size, not a trend within families.
In the HellaSwag cohort the correlation remains with family means removed ($r=0.79$--$0.88$).

Calibrated CKA rises up to 3M and then falls slightly in the PRH cohort (3 of 12 LLMs rise from 3M to 10M and from 10M to 100M).
Comparing independently trained runs, global alignment increases for at least 95\% of run pairs only up to 1M in the PRH cohort and at no step in the HellaSwag cohort, whereas local alignment does so at every step (App.~\ref{app:rev-ci}).
On MIMIC-IV it does not rise either (App.~\ref{app:rev-mimic}).

We split each RBF kernel into a part between coding systems (each code replaced by the mean of its system) and a part within systems (the kernel centred within each system), and compute calibrated CKA on each part.
The between-system part is high and flat ($0.535$--$0.575$ in the PRH cohort) and is already reached by the 10k model.
The within-system part rises at every size step, with a CI above zero, in both cohorts (PRH $0.069\to0.217$, HellaSwag $0.057\to0.194$), as local alignment does.
The plateau of total CKA is therefore consistent with coding-system structure that even small life models capture, while the finer structure keeps improving with size.
Kernel choice does not change this. Other bandwidths ($\sigma=0.5$, $2$ and the median distance), a linear kernel and a common cap of 64 or 16 principal components all keep the peak at 3M. In the PRH cohort the correlation with performance still changes strongly with life-model size under every full-width kernel.
The within-system part and the PCA-capped variants have one sign at every size.

\FloatBarrier
\section{Registry co-occurrence}
\label{app:pmi}
The PRH proposes that models converge by capturing related co-occurrence statistics.
Factorising the registry's positive pointwise mutual information (PPMI) matrix for the 3{,}000 most frequent codes into 256 dimensions gives a representation that shares neighbours with both modalities (mKNN $0.30$ with the reference life model and $0.21$--$0.23$ with text embedders).
Whole-history PMI correlates with cosine similarity at $0.28$ for the static table, $0.12$ for contextual vectors and $0.12$--$0.21$ for text embedders; contextual vectors track one- or two-event windows and next-event transitions more closely than whole histories, increasingly so with model size.
Removing the association of ranked pairwise distances with PMI retains $79$--$96\%$ of life--text agreement, whereas adjusting for the taxonomy retains $31$--$49\%$ for static embeddings and at most a third in context.
Life representations track local co-occurrence, but this measured PMI proxy does not explain most of their shared distance structure with text.

This comparison uses the 3{,}000 most frequent codes and text embedders.
A matched comparison uses the primary protocol: the same 1{,}024 codes, both LLM cohorts, the best layer pair and 200 permutations repeating the search.
The counts cover every life of the training cohort, visited in a fixed random order and cut to the first 4{,}096 tokens as for the contextual vectors (12.2 billion tokens); representations are exported after 20{,}000, 100{,}000 and 1 million lives and after the full cohort.
Each of the 1{,}024 codes is counted against the full vocabulary in three ways, with each token counted once per record.
Codes found in fewer than five people of a sample receive a zero vector (198 codes at 20{,}000 lives, 34 at 100{,}000, none beyond).

All three baselines score a pair of tokens with the pointwise mutual information \citep[PMI;][]{church1990pmi}, $\mathrm{PMI}(c,t)=\log[\hat P(c,t)/(\hat P(c)\hat P(t))]$: the logarithm of how much more often the two occur together than if they were independent.
Negative values, pairs rarer than chance, are set to zero, giving positive PMI \citep[PPMI;][]{bullinaria2007ppmi}, and the context frequencies $\hat P(t)$ are smoothed with exponent $\alpha=0.75$ \citep{levy2015distributional}.
The baselines differ in what counts as occurring together.

\emph{First-order Markov chain.}
The consecutive-record counts form the transition table of a first-order Markov chain over records.
With $C[c,t]$ the number of consecutive record pairs $(e_i,e_{i+1})$ in which $c\in e_i$ and $t\in e_{i+1}$, and $n(c)$ the number of records that contain $c$,
\begin{equation}
\hat P(t\in e_{i+1}\mid c\in e_i)=\frac{C[c,t]}{n(c)}.
\label{eq:markov}
\end{equation}
The representation stores each entry as a lift rather than a probability, $\mathrm{PMI}(c,t)\approx\log[\hat P(t\in e_{i+1}\mid c\in e_i)/\hat P(t)]$ with $\hat P(t)$ the share of records containing $t$: the logarithm of how much more often $t$ follows $c$ than chance predicts.
A code's vector concatenates its outgoing row with its incoming row, the same statistic for the reversed chain.

\emph{$\pm5$-record window.}
With $B[c,t]$ the number of record pairs $(e_i,e_j)$ with $|i-j|\le5$ (including $j=i$) in which $c\in e_i$ and $t\in e_j$, and $W$ the number of such pairs, $\mathrm{PMI}(c,t)=\log[(B[c,t]/W)/(\hat P(c)\hat P(t))]$ asks whether $t$ occurs within five records of $c$, in either direction, more often than chance.
This is the record-level counterpart of the symmetric context window of word vectors, whose skip-gram training implicitly factorises a shifted PMI matrix \citep{levy2014implicit}.
It keeps proximity but not order.

\emph{Bag of events.}
Each life is treated as a document and its codes as words, ignoring time.
With $A[c,t]$ the number of lives that contain both $c$ and $t$, $d(c)$ the number of lives that contain $c$ and $M$ the number of lives, $\mathrm{PMI}(c,t)=\log[(A[c,t]/M)/((d(c)/M)(d(t)/M))]$.
This is the bag-of-words co-occurrence of a document collection applied to lives, and it keeps neither order nor proximity.

For each baseline, the 1{,}024 PPMI rows are embedded exactly through the eigendecomposition of their Gram matrix.
A fixed random rotation preserves every cosine but keeps the protocol's 95th-percentile clipping from truncating the leading components, which otherwise costs the window and Markov vectors $0.03$--$0.04$.

Each baseline is a table over pairs of the 23{,}657 training tokens.
The Markov table is ordered, with $23{,}657^2\approx5.6\times10^{8}$ entries; the window and bag-of-events tables are symmetric, with approximately $2.8\times10^{8}$ distinct entries each.
The vectors of the 1{,}024 codes read approximately $4.8\times10^{7}$ Markov entries (their rows and columns) and $2.4\times10^{7}$ entries of each symmetric table; on the full cohort $1.7\times10^{6}$ (Markov), $1.5\times10^{6}$ (window) and $4.9\times10^{6}$ (bag of events) of them are positive.
For comparison with these counted entries, the 10k, 100k and 1M life models have about 0.4M, 1.6M and 4M trained parameters, including the tied embedding table.

All count representations exceed their permutation thresholds.
Table~\ref{tab:countalignment} reports their mean calibrated mKNN as the number of training lives increases.
The gains of the two record-level baselines shrink with data, while the bag of events is still rising.

\begin{table}[!htbp]
  \centering\small
  \caption{Mean calibrated local alignment (mKNN) of the count baselines with each LLM cohort. Columns give the number of training lives used to construct the counts; all comparisons use the primary 1{,}024 codes.}
  \label{tab:countalignment}
  \begin{tabular}{lrrrrr}
    \toprule
    & \multicolumn{4}{c}{PRH cohort} & HellaSwag cohort \\
    \cmidrule(lr){2-5}\cmidrule(lr){6-6}
    Baseline & 20{,}000 & 100{,}000 & 1 million & Full cohort & Full cohort \\
    \midrule
    Markov & 0.138 & 0.190 & 0.221 & 0.233 & 0.213 \\
    Window & 0.130 & 0.178 & 0.210 & 0.221 & 0.203 \\
    Bag of events & 0.043 & 0.059 & 0.085 & 0.111 & 0.101 \\
    \bottomrule
  \end{tabular}
\end{table}

On the full cohort, the Markov vectors exceed the 10k life model ($0.209$ and $0.196$ in the PRH and HellaSwag cohorts, respectively) for all 12 PRH LLMs and 22 of the 25 HellaSwag LLMs.
They exceed the 100k model ($0.226$ and $0.210$) for 11 of 12 and 18 of 25 LLMs, respectively.
The 1M model ($0.261$ and $0.240$) exceeds the Markov vectors for every LLM; the 100M model reaches $0.282$ and $0.258$.
The window vectors exceed the 10k model for 12 of 12 and 19 of 25 LLMs, and the 100k model for 3 of 12 and none of 25.
The bag of events stays below the 10k model for every LLM.

The local alignment of the count vectors also correlates with language performance ($r=0.60$--$0.93$; $0.82$ and $0.93$ for the Markov vectors).
So does their global alignment with the HellaSwag cohort: calibrated RBF CKA of $0.29$ (Markov), $0.37$ (window) and $0.19$ (bag of events), against $0.42$--$0.48$ for the life models, correlates with HellaSwag accuracy at $r=0.88$--$0.91$.

The margin of the life models over the Markov vectors grows with size: $-0.023$, $-0.007$, $0.028$, $0.035$, $0.042$ and $0.050$ from 10k to 100M in the PRH cohort, and $-0.018$, $-0.003$, $0.027$, $0.032$, $0.037$ and $0.045$ in the HellaSwag cohort.
Across LLMs, its correlation with language performance turns from negative for the 10k and 100k models ($r=-0.94$ and $-0.89$ with HellaSwag accuracy), where the counts account for the agreement, to positive from 3M upwards ($0.62$, $0.67$ and $0.74$ for 3M, 10M and 100M); in the PRH cohort it is $0.10$, $0.23$ and $0.73$.

Next-token prediction also learns relations within individual records, not only across events separated in time.

\subsection{Training on shuffled histories}\label{app:rev-shuffled}
We test whether the life models' advantage over co-occurrence counts depends on temporal order.
We trained two seeds of the 3M model, with the training setup of the main text, on shuffled histories. Each time a life is drawn during training, its records are placed in a new random order, and each record keeps its tokens together.
We compare them with the two ordered 3M runs and with the first-order Markov counts above, built from the full training cohort (Table~\ref{tab:rev-shuffled}).
All vectors, including the counts, use the zero mask of App.~\ref{app:rev-subsets}, and we extract each model's vectors from histories in the order the model was trained on.
We summarise each seed by the share $R=(S-M)/(O-M)$ of the ordered model's advantage over the counts that the shuffled-trained model keeps, where $S$, $O$ and $M$ are the shuffled-trained, ordered and Markov scores.

For local alignment, the shuffled-trained models score at the level of the Markov counts and keep almost none of the ordered models' advantage ($R=-0.05$ to $0.09$ over the two seeds and two cohorts).
Their correlation with performance also drops in the PRH cohort ($0.63$--$0.67$, CIs reaching zero, against $0.88$), but not in the HellaSwag cohort ($0.91$--$0.92$).
For global alignment they keep about two thirds of the margin over the counts ($R=0.65$--$0.73$).
When we extract their vectors from chronologically ordered histories instead, the shuffled-trained models score slightly lower, and the conclusion is the same.
So the local advantage over transition counts depends on temporal order, whereas much of the global structure does not.

\begin{table}[!htbp]
  \centering\small
  \caption{3M life models trained on ordered and on shuffled histories, against the first-order Markov counts (calibrated scores, mean over LLMs).
  $R$ is the share of the ordered model's advantage over the counts kept by the shuffled-trained model of the same seed, with its LLM-bootstrap CI.}
  \label{tab:rev-shuffled}
  \setlength{\tabcolsep}{4pt}
  \begin{tabular}{l cc cc}
    \toprule
    & \multicolumn{2}{c}{Local (mKNN)} & \multicolumn{2}{c}{Global (CKA)} \\
    \cmidrule(lr){2-3}\cmidrule(lr){4-5}
    & PRH & HellaSwag & PRH & HellaSwag \\
    \midrule
    Ordered, seed 73 / seed 1 & 0.259 / 0.262 & 0.236 / 0.240 & 0.498 / 0.502 & 0.466 / 0.469 \\
    Shuffled, seed 73 / seed 1 & 0.223 / 0.225 & 0.206 / 0.209 & 0.426 / 0.445 & 0.402 / 0.416 \\
    Markov counts & 0.225 & 0.206 & 0.289 & 0.284 \\
    \midrule
    $R$, seed 73 & $-0.05$ [$-0.11$, 0.01] & 0.00 [$-0.06$, 0.07] & 0.66 [0.64, 0.67] & 0.65 [0.63, 0.66] \\
    $R$, seed 1 & 0.02 [$-0.04$, 0.08] & 0.09 [0.03, 0.15] & 0.73 [0.72, 0.74] & 0.71 [0.70, 0.73] \\
    \bottomrule
  \end{tabular}
\end{table}

\FloatBarrier
\section{Life-model scaling at fixed data}
\label{app:lossscaling}
\begin{figure}[!htbp]
  \centering
  \includegraphics[width=\linewidth]{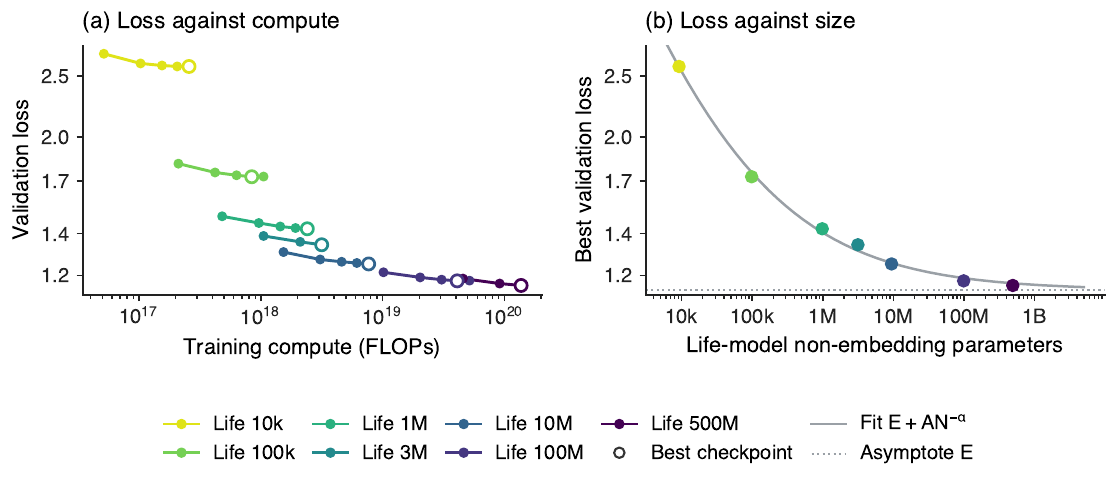}
  \caption{Life-model validation loss at fixed data.
  (a) Validation loss after every epoch against training compute, estimated as $6ND$~\citep{kaplan2020scaling} with $N$ counting non-embedding and output-layer parameters and $D$ the tokens seen (attention over the context is omitted); open circles mark the best checkpoints.
  (b) Best validation loss against non-embedding parameters with the saturating fit $E+AN^{-\alpha}$ (solid) and its asymptote $E$ (dotted).
  The 3M curve is the three-epoch seed run with the recipe of the other sizes; the 3M checkpoint of the alignment comparisons has no exported training curve.}
  \label{fig:lossscaling}
\end{figure}

All life models are trained on the same registry corpus, 12.6 billion tokens per epoch (the 100M and 500M runs count slightly longer epochs; Table~\ref{tab:runs}), so the size series tests larger models on fixed data.
The primary 3M run uses 180k tokens per update; the other primary runs use 120k.
Figure~\ref{fig:lossscaling} relates their validation loss to training compute and size; the diminishing gains motivate stopping the series at 500M non-embedding parameters.

Best validation loss falls from $2.591$ at 10k to $1.252$ at 10M and $1.176$ at 100M, but only to $1.156$ at 500M: the last step gains $0.020$ for $3.3$ times the training compute, against $0.076$ from 10M to 100M.
The 100M model stops improving after four epochs, and its validation loss rises slightly in the fifth ($1.1761$ to $1.1771$) while its training loss keeps falling, so further passes over the same histories no longer help at this size.
A saturating fit $L(N)=E+AN^{-\alpha}$ to the best losses of the seven sizes gives $E=1.14$ and $\alpha=0.36$; the 500M model lies $0.02$ above this asymptote, and the fit predicts $1.149$ at 5B parameters.
Dropping the 10k point lowers the asymptote to $1.09$ and the 5B prediction to $1.12$, still within $0.04$ of the 500M model.
For reference, about 20 training tokens per parameter are compute-optimal for language models~\citep{hoffmann2022chinchilla}, which would match the 12.6 billion tokens of the training cohort to about 0.6B parameters, and repeated data loses value after a few epochs~\citep{muennighoff2023dataconstrained}; this text-derived heuristic is not a limit on useful capacity for this task.
Local alignment follows validation loss across the size series (Fig.~\ref{fig:capacity}) and at a fixed parameter budget (App.~\ref{app:shape}), and from 100M to 500M both the loss gain and the alignment gain shrink (Fig.~\ref{fig:capacity}a).

\FloatBarrier
\section{A second population: MIMIC-IV}
\label{app:rev-mimic}
MIMIC-IV contains de-identified hospital records of patients in the United States and is available to any credentialed researcher through PhysioNet \citep{johnson2023mimiciv}. We use version 3.1.
Its events cover diagnoses and procedures (ICD-9 and ICD-10), laboratory results, prescriptions and drug administrations, intensive-care chart items, admissions, transfers and discharges, billing codes and demographics.
We convert its event streams to the Medical Event Data Standard \citep[MEDS;][]{arnrich2024meds,mcdermott2026meds} and train the public autoregressive next-code transformer of the MEDS ecosystem \citep{mcdermott2025medseicar}, with four blocks and a context of 512 codes, at seven sizes, from 0.26M to 31.7M parameters, with training compute from $2.5\times10^{14}$ to $1.024\times10^{18}$ FLOPs.
At the four smaller sizes we use compute-optimal models trained with the same code. At each of the three larger sizes we trained one to three widths with the same compute and kept the model with the lowest tuning loss.
Code vectors are averaged over a code's occurrences in the histories of 20{,}000 held-out patients, as for the registry (28.6 million code positions, from each patient's first 4{,}096 codes).
The gallery contains 1{,}024 codes drawn as in the main text (NumPy RandomState(0)) from codes with an English description.
The descriptions are the titles and names of the public vocabularies (ICD-9-CM and ICD-10-CM titles, RxNorm and LOINC names, and the MIMIC-IV item dictionaries).
We extract features of these descriptions from all 37 LLMs and score them with the unchanged scorer.

Table~\ref{tab:rev-mimic} reproduces the registry pattern.
Local alignment rises at each of the six size steps for every LLM in both cohorts (12/12 and 25/25, every step's CI above zero), and it correlates with language performance at every size ($r=0.83$--$0.96$ in the PRH cohort, $0.78$--$0.92$ in the HellaSwag cohort).
It follows tuning loss closely. Over all 14 trained models, including the other widths we trained and one rerun, the Spearman correlation of mean alignment with $-$loss is $0.99$ in both cohorts.
With the same training compute, alignment follows loss rather than width. For the largest model, the two wider variants, trained with a lower learning rate, reach a slightly higher loss and align less (0.218 against 0.227).
Eight training runs of the smallest model span $0.138$--$0.149$, below every larger model.
Global alignment does not rise. Calibrated RBF CKA stays between $0.46$ and $0.49$ in the PRH cohort and between $0.44$ and $0.47$ in the HellaSwag cohort.
The registry controls give the same result. For the largest model, a null within coding systems leaves $0.158$ ($r=0.91$) and neighbours from other coding systems $0.100$ ($r=0.87$). Across sizes the correlation with performance outside the coding system is $0.53$--$0.91$ (PRH) and $0.89$--$0.97$ (HellaSwag).
At $k=5$ and $k=20$, mean alignment also rises at every size step, and its correlation with performance is $0.73$--$0.87$ and $0.74$--$0.93$ (PRH cohort).
In the HellaSwag cohort the partial correlation with accuracy at fixed LLM size is $-0.08$ to $0.32$, so MIMIC-IV does not separate size from capability either (App.~\ref{app:rev-capability}).

\begin{table}[!htbp]
  \centering\small
  \caption{MIMIC-IV life models at seven sizes, scored against all 37 LLMs with the protocol of the main text.
  Width is the hidden size, parameters exclude embeddings, and loss is the tuning loss.
  mKNN and CKA are calibrated means over the LLMs of a cohort, and $r$ is the Pearson correlation of mKNN with performance across those LLMs.}
  \label{tab:rev-mimic}
  \setlength{\tabcolsep}{4pt}
  \begin{tabular}{lrrrccccc}
    \toprule
    & & & & \multicolumn{3}{c}{PRH cohort (12)} & \multicolumn{2}{c}{HellaSwag cohort (25)} \\
    \cmidrule(lr){5-7}\cmidrule(lr){8-9}
    Compute (FLOPs) & Width & Params & Loss & mKNN & $r$ & CKA & mKNN & $r$ \\
    \midrule
    $2.5\times10^{14}$ & 64 & 0.26M & 1.771 & 0.145 & 0.83 & 0.485 & 0.141 & 0.79 \\
    $1.0\times10^{15}$ & 96 & 0.59M & 1.624 & 0.160 & 0.88 & 0.485 & 0.156 & 0.78 \\
    $4.0\times10^{15}$ & 160 & 1.6M & 1.499 & 0.174 & 0.91 & 0.483 & 0.169 & 0.79 \\
    $1.6\times10^{16}$ & 224 & 3.2M & 1.402 & 0.187 & 0.92 & 0.476 & 0.181 & 0.84 \\
    $6.4\times10^{16}$ & 384 & 9.4M & 1.323 & 0.197 & 0.96 & 0.475 & 0.193 & 0.88 \\
    $2.56\times10^{17}$ & 544 & 18.9M & 1.266 & 0.206 & 0.94 & 0.486 & 0.199 & 0.86 \\
    $1.024\times10^{18}$ & 704 & 31.7M & 1.229 & 0.227 & 0.95 & 0.456 & 0.219 & 0.92 \\
    \bottomrule
  \end{tabular}
\end{table}

The static input embeddings of the MIMIC-IV models align less than their contextual vectors at every size (Table~\ref{tab:rev-staticdepth}b).
Unlike the registry embeddings (App.~\ref{app:rev-scope}), they rise with model size, at five of the six size steps.

\subsection{US and Danish life models}\label{app:usdanish}
The registry records diagnoses in the Danish version of ICD-10, and MIMIC-IV in ICD-10-CM, the US clinical modification.
Both extend the three-character categories of the WHO ICD-10, so we map every diagnosis code to its WHO category. For instance, all codes that begin with I21 (acute myocardial infarction) map to I21.
We keep a category on each side if its codes occur at least five times in that side's extraction sample of 20{,}000 people.
This leaves 183 categories on the registry side, and 207 on the US side, from the 380 ICD-10-CM diagnosis codes in the MIMIC-IV vocabulary.
The 182 categories present on both sides contain 1{,}360 Danish and 323 US codes and span 18 of the 22 ICD-10 chapters.
The largest chapters are symptoms and abnormal findings (38 categories), circulatory diseases (25), digestive diseases (18), factors influencing health status and contact with health services (18), endocrine and metabolic diseases (13), mental and behavioural disorders (12) and respiratory diseases (10).

A category's vector is the occurrence-weighted mean of the vectors of its codes, that is, the mean over every occurrence of the category.
We compare every MIMIC-IV model with every registry model with the scorer of the main text (calibrated mKNN with $k=10$, the best layer pair and 200 permutations of the categories that repeat the layer search).
Figure~\ref{fig:usdanish} gives all 49 comparisons, seven US by seven Danish models, and Section~\ref{sec:usdanish} discusses them.
The remaining analyses cover the 42 comparisons with the Danish models from 10k to 100M.
A stricter null that permutes categories only within ICD-10 chapters leaves $0.063$--$0.170$.
Restricting neighbours to categories from other chapters, in both models and calibrated against the same null, leaves $0.045$--$0.136$.
At the four-character level (192 shared subcategories), agreement ranges from $0.105$ to $0.289$.
In every one of these analyses, all 42 comparisons exceed all 200 permutations.

\section{Images under the same protocol: DINOv2}\label{app:rev-dinov2}
\citet{groger2026aristotelian} report that the global capability trend between vision and language models weakens after calibration.
To compare their result with ours under one protocol, we extracted DINOv2-S/B/L/G features of the 1{,}024 WIT images of \citet{huh2024prh} and \citet{groger2026aristotelian} and features of their captions from all 37 LLMs, and scored them with our scorer unchanged. DINOv2 takes the place of the life models.

We first reproduce the published values.
For the 48 pairs of the four DINOv2 models and the 12 PRH-cohort LLMs, our raw and calibrated RBF CKA match those of \citet{groger2026aristotelian} (largest difference $0.0005$), and our mKNN matches that of \citet{huh2024prh} to a median difference of $0.003$ (largest $0.014$, for DINOv2-S).
Their pooled statistic, the correlation of LLM rank with the score over all pairs, falls with calibration from $0.90$ to $0.61$ on these 48 pairs, with their published values and with ours.
Our scorer also searches concatenated layers, which is the only difference between the two protocols. With it the statistic falls from $0.88$ to $0.53$.
The values they report, $0.83$ and $0.35$, pool 17 vision models.
Our life models show no pooled trend in this cohort ($0.01$ raw, $0.02$ calibrated).

Analysed per model, as in the main text, images and life events give the same result (Table~\ref{tab:rev-dinov2}).
In the PRH cohort, DINOv2's CKA correlates with performance at $0.62$--$0.69$, but with family means removed it is negative ($-0.34$ to $-0.41$), as for the life models (App.~\ref{app:rev-global}).
In the HellaSwag cohort DINOv2 has strong correlations with accuracy, also within families, as the life models do.
The global capability trend therefore depends on the cohort for both modalities.

\begin{table}[!htbp]
  \centering\small
  \caption{Correlation of calibrated RBF CKA with performance for DINOv2 on the 1{,}024 WIT image--caption pairs.
  Each entry gives the Pearson $r$ across the LLMs of a cohort and, below it, $r$ with family means removed.}
  \label{tab:rev-dinov2}
  \begin{tabular}{ll cccc}
    \toprule
    Cohort & & DINOv2-S & DINOv2-B & DINOv2-L & DINOv2-G \\
    \midrule
    PRH & $r$ & 0.69 & 0.62 & 0.67 & 0.68 \\
        & within families & $-0.34$ & $-0.41$ & $-0.41$ & $-0.41$ \\
    HellaSwag & $r$ & 0.85 & 0.82 & 0.84 & 0.89 \\
        & within families & 0.86 & 0.86 & 0.85 & 0.91 \\
    \bottomrule
  \end{tabular}
\end{table}

\end{document}